\documentclass[11pt,a4paper]{article}
\usepackage[T1]{fontenc}
\usepackage{lmodern,microtype}
\usepackage[margin=26.5mm,includefoot,footskip=8mm]{geometry}
\usepackage{amsmath,amssymb,amsthm,booktabs}
\usepackage[hidelinks]{hyperref}
\hypersetup{pdftitle={Prompt length and computability in Solomonoff prediction over a finite horizon},pdfauthor={Fengqi Hou}}
\newtheorem{theorem}{Theorem}
\newtheorem{lemma}[theorem]{Lemma}
\newtheorem{corollary}[theorem]{Corollary}
\newtheorem*{selectioncor}{Corollary to Theorem~\ref{thm:selector}}
\newtheorem*{pathcor}{Corollary (from any starting history)}
\newtheorem*{countcor}{Corollary (number of successful steps)}
\newtheorem*{familycor}{Corollary to Theorems~\ref{thm:main} and~\ref{thm:selector}}
\newtheorem{proposition}[theorem]{Proposition}
\newcommand{\B}{\{0,1\}}
\newcommand{\TV}{d_{\mathrm{TV}}}
\newcommand{\eps}{\varepsilon}
\newcommand{\PP}{P_U}
\newcommand{\Rcost}{R^\delta_{U,\mu}}
\newcommand{\Lcost}{L^\delta_{U,\mu}}
\newcommand{\leanid}[1]{\texttt{\detokenize{#1}}}
\title{\vspace{-1.8em}Prompt length and computability in\\Solomonoff prediction over a finite horizon}
\author{Fengqi Hou\\[3pt]\small Beijing Innovation Center of Humanoid Robotics (X-Humanoid)}
\date{}

\begin{document}
\hyphenation{Algorithmic classification}
\maketitle

\begin{abstract}
\setlength{\parskip}{4.5pt}
How many bits must we append to a history to bring the normalized Solomonoff forecast
for the next \(H\) bits within total variation distance \(\delta\) of a target?
Can one program find such a prompt for every finite history?

Fix a universal monotone machine \(U\). First let the target be the distribution
of the first \(H\) bits of a computable stationary binary process \(\mu\).
For each history of at most \(n\) bits, take the length of its shortest
successful prompt. Write \(\Rcost(n,H)\) for the largest of these lengths.

We prove matching upper and lower bounds. For \(0<\delta<1/2\), all sufficiently large \(n\) and every
\(1\le H\le n\) with \(n/H\ge\log_2(H+4)\),
\[
 \boxed{\Rcost(n,H)=\Theta_{U,\mu,\delta}\!\bigl(H\log_2(2+n/H)\bigr)}\,.
\]

Now fix \(H\ge1\) and \emph{any} target distribution on \(H\)-bit strings,
even a noncomputable one. Let \(q_*\) be the probability of a least likely
string. A prompt selection function assigns a finite prompt to each finite
history. For every computable selection function, including the one that
always returns the empty prompt, the supremum of the error over all
histories is \(1-q_*\). No finite history attains it.

For every fixed \(0<\delta\le1\), \textbf{there exist exactly \(2^{\aleph_0}\)
prompt selection functions} that succeed on every finite history.

If \(0<\delta<1-q_*\), \textbf{all such functions are noncomputable},
and no single program can compute the minimum successful prompt
length for every finite history.

If \(1-q_*\le\delta\le1\), \textbf{every selection function succeeds}.
The empty prompt always works, so the minimum length is zero.

We formalize both theorems and their corollaries in Lean~4.
\end{abstract}

\section{The shortest successful prompt}\label{sec:result}
Suppose we want the next token from a large language model to be \texttt{Yes}
with probability at least \(75\%\). How short can the prompt be?
If every history has a suitable prompt, can one algorithm find one for each history?

We study these questions for Solomonoff prediction. A history \(h\) is any
finite binary string. For example, \(h=p_1r_1p_2r_2\) could record two prompts
and two replies. We append a single prompt \(p\) and evaluate the forecast
before sampling a reply.

Write \(\B^*\) for the finite binary strings, \(\eps\) for the empty string, \(xy\) for concatenation, and \(|x|\) for length. We write \(\log\) for the base-two logarithm and \(\ln\) for the natural logarithm.
A monotone Turing machine \(G\) reads input bits from left to right as needed and can only append bits to its output.
We fix a universal monotone machine \(U\). For each such \(G\), there is a finite binary program \(d\) such that \(U(d\omega)=G(\omega)\) for every infinite binary stream \(\omega\). Here \(d\omega\) means \(d\) followed by \(\omega\).

We give \(U\) an infinite stream of independent fair bits with law \(\lambda\).
The input begins with any given finite string \(d\) with probability \(\lambda(d)=2^{-|d|}>0\).

Let \(M=M_U\) denote the Solomonoff semimeasure associated with \(U\)~\cite{solomonoff}.
For any finite binary string \(x\), \(M(x)\) is the probability that the output of \(U\) begins with \(x\).
For any \(x\), a program \(d_x\) can make \(U\) print \(x\) regardless of the bits that follow \(d_x\). Hence \(M(x)\ge\lambda(d_x)>0\).

After \(x\), the predictor compares \(M(x0)\) and \(M(x1)\). It gives bit \(a\) its share of their sum~\cite[Definition~7]{lhg}.
\begin{equation}\label{eq:normalization}
  \PP(a\mid x)=\frac{M(xa)}{M(x0)+M(x1)},\qquad a\in\B .
\end{equation}
\begingroup

\setlength{\abovedisplayskip}{4.5pt plus 2pt minus 2pt}
\setlength{\belowdisplayskip}{4.5pt plus 2pt minus 2pt}
\setlength{\belowdisplayshortskip}{4pt plus 2pt minus 2pt}
By the chain rule, we multiply the conditional probabilities of the bits in a string. Each bit is conditioned on the history and the bits before it. For example, \(\PP(01\mid x)=\PP(0\mid x)\PP(1\mid x0)\).
Write \(\PP^H(\cdot\mid x)\) for the resulting distribution on \(H\)-bit strings and \(\PP(y)=\PP(y\mid\eps)\), with \(\PP(\eps)=1\).

Let \(\mu\) be a law on infinite binary sequences, with \(\mu(w)\) the probability that a draw begins with \(w\). The target \(\mu_H\) is the law of the \emph{first} \(H\) bits of that draw, so \(\mu_H(w)=\mu(w)\) for \(|w|=H\). We use the same target for every history.

An event \(E\) is any set of \(H\)-bit strings. The total variation distance between two distributions \(Q,Q'\) on \(\B^H\) is the largest absolute difference between their probabilities for an event,
\(\TV(Q,Q')=\max_{E\subseteq\B^H}|Q(E)-Q'(E)|\).

Fix a tolerance \(\delta\in[0,1]\). For each history \(h\), we consider the length of the shortest successful prompt. We then take the largest such length over histories of at most \(n\) bits.
\begin{align}
 \Lcost(h,H)&=\min\{\,|p|:p\in\B^*,\ 
                 \TV(\PP^{H}(\cdot\mid hp),\mu_H)\le \delta\,\},\label{eq:local}\\
 \Rcost(n,H)&=\max_{h\in\B^*,\,|h|\le n}\Lcost(h,H).\label{eq:worst}
\end{align}
The prompt \(p\) may depend on \(U,\mu,\delta,h,H\). If none succeeds, set \(\Lcost(h,H)=+\infty\).

The upper bound assumes a \emph{computable} law \(\mu\), meaning that one algorithm approximates \(\mu(w)\) to any requested precision for every \(w\). The lower bound assumes a \emph{stationary} law. Discarding the first bit of a draw from such a law leaves the same law on the remaining sequence. Equivalently, \(\mu(0w)+\mu(1w)=\mu(w)\) for every \(w\).

\begin{theorem}\label{thm:main}
Fix a universal monotone machine \(U\).
\begin{enumerate}
\item\label{part:upper} For every \(0<\delta<1\) and every computable binary law \(\mu\), there is a constant \(C_{U,\mu,\delta}>0\) such that for all integers \(1\le H\le n\),
\begin{equation}\label{eq:upper}
 \Rcost(n,H)\le C_{U,\mu,\delta}H
   \big[\log(2+n/H)+\log\log(H+4)\big].
\end{equation}
\item\label{part:lower} For every \(0<\delta<1/2\), there are constants \(c_{U,\delta}>0\) and \(T_{U,\delta}\ge2\) that work for every stationary binary law \(\mu\). For all integers \(1\le H\le n\) with \(n/H\ge T_{U,\delta}\),
\begin{equation}\label{eq:lower}
 \Rcost(n,H)\ge c_{U,\delta} H\log(n/H).
\end{equation}
\end{enumerate}
Fix \(0<\delta<1/2\) and a computable stationary law \(\mu\). For all sufficiently large \(n\), every \(H\) with \(1\le H\le n\) and \(n/H\ge\log(H+4)\) satisfies
\begin{equation}\label{eq:match}
 \Rcost(n,H)=\Theta_{U,\mu,\delta}\!\big(H\log(2+n/H)\big).
\end{equation}
Thus the cost lies between two positive constant multiples of \(H\log(2+n/H)\). These constants may depend on \(U,\mu,\delta\) and work for every \(n,H\) in the stated range.
\end{theorem}
\endgroup

In~\eqref{eq:upper} each history can use its own prompt. In~\eqref{eq:lower} one history defeats \emph{every} prompt shorter than \(c_{U,\delta}H\log(n/H)\).

\smallskip
\noindent\emph{A follow-up after any reply.} Suppose a user sends \(p_1\) after a history \(h_0\) and receives a reply \(r_1\). The next turn starts from \(h=h_0p_1r_1\). Whatever the reply, take \(n\ge\max\{|h|,H\}\). Under the assumptions of~\eqref{eq:upper}, there is a follow-up \(p_2\) such that
\[
 \TV\bigl(\PP^H(\cdot\mid h_0p_1r_1p_2),\mu_H\bigr)\le\delta
 \quad\text{and}\quad |p_2|=\Lcost(h,H)\le\Rcost(n,H).
\]
Only \(|p_2|\) counts in~\eqref{eq:local}. The same constant \(C_{U,\mu,\delta}\) in~\eqref{eq:upper} works at every turn.

\paragraph{Why the lower bound stops at one half.}
For a fair coin and \(H=1\), the error of the empty prompt after any
history \(h\) is \(|\PP(1\mid h)-1/2|\le1/2\). Thus \(\delta\ge1/2\)
gives \(\Rcost(n,1)=0\) for every \(n\), so~\eqref{eq:lower} cannot extend
to this range. The upper bound~\eqref{eq:upper} still holds for \(1/2\le\delta<1\).

\begingroup
\small
\par\medskip\noindent\textbf{Can we find the prompt?}
For fixed \(H\ge1\), any target and any positive tolerance,
every history has a successful prompt. Section~\ref{sec:selection} shows
that a single program can choose one for all histories exactly when
\(\delta\ge1-\min_{y\in\B^H}\mu_H(y)\).
Section~\ref{sec:computable} asks what changes when we can compute the forecast.

\paragraph{Earlier results.}
Cosma~\cite[Definition~4]{cosma} asks for the shortest allowed prompt
that produces a given answer under deterministic decoding.
For fixed \(H\), Genewein et al.~\cite[Appendix~E]{genewein} use independent
blocks to argue that a prompt can bring Solomonoff's forecast arbitrarily
close to any computable target. They also ask whether one short
prompt can keep the error small at every output length.

Chernov and Hutter~\cite[Theorem~1]{ch05} and later Chernov, Hutter and
Schmidhuber~\cite[Theorem~1]{chs} bound how much Solomonoff's semimeasure
can underestimate the probability of a continuation. We use this bound
to count blocks in our second proof of~\eqref{eq:upper}.

Suppose a sequence follows a computable rule that fixes infinitely many bits.
At those positions, the probability \(e_i\) of the wrong bit tends to zero~\cite[Theorem~10]{lhg}.
For fixed \(\gamma>1\), Bauwens and Kuznetsov~\cite[Theorem~1.1]{bk}
bound \(\sum_i e_i^\gamma\) by a quantity exponential in the program length.
For~\eqref{eq:lower} we use a sharper bound for \(\gamma=2\) from Milovanov's library~\cite{milovanov}.
Write \(e_i^*\) for the probability that the predictor in that library assigns
to the wrong bit. Then \(\sum_i (e_i^*)^2\) is at most the prefix complexity
of the rule's index plus a constant.

\paragraph{What we add.}
We bound the number of bits needed to reach a given accuracy after
an existing history. One history defeats every prompt shorter than
our lower bound. For fixed \(H\), we also find the exact supremum of
the error over histories for each computable prompt selection function.

\par\endgroup
\section{How short can a successful prompt be?}\label{sec:upper}
\begingroup

\setlength{\abovedisplayskip}{4.5pt plus 2pt minus 2pt}
\setlength{\belowdisplayskip}{4.5pt plus 2pt minus 2pt}
\setlength{\belowdisplayshortskip}{4pt plus 2pt minus 2pt}
Suppose we want \texttt{0000} with probability at least \(90\%\).
We might still see it if its probability were only \(20\%\).
What matters is the forecast before we sample a reply.

Here we only need to show that a short prompt exists. We pad \(h\) with
zeros to a block boundary. While the error exceeds \(\delta\), we add a
block to the same prompt. We never sample a reply between blocks.

Why must we eventually stop? Compare the probability that \(\PP\)
assigns to the blocks with their probability under independent draws
from the target. We choose each block to multiply this ratio by less
than \(1-\delta\). Lemma~\ref{lem:block} gives a fixed positive lower bound
on the ratio. This limits the number of blocks even if the error
sometimes rises.

\medskip
\noindent\textbf{From machine output to forecast probabilities.}
After outputting \(x\), the universal monotone machine \(U\) may halt or continue running forever without producing another bit. Hence \(M\) satisfies the tree semimeasure inequality \(M(x0)+M(x1)\le M(x)\). Write \(y=a_1\cdots a_k\) with \(a_i\in\B\), and set \(z_0=x\) and \(z_i=z_{i-1}a_i\).
By~\eqref{eq:normalization} and the chain rule, for any finite binary strings \(x,y\in\B^*\),
\begin{equation}\label{eq:raw}
  \PP(y\mid x)
  = \prod_{i=1}^k \PP(a_i\mid z_{i-1})
  \ge \prod_{i=1}^k \frac{M(z_i)}{M(z_{i-1})}
  = \frac{M(xy)}{M(x)}.
\end{equation}
At step \(i\), the denominator in~\eqref{eq:normalization} is at most \(M(z_{i-1})\). Each intermediate \(M(z_i)\) cancels.

\medskip
\noindent\textbf{How many bits describe an object?}
Fix an optimal conditional prefix machine \(V\). For each auxiliary input \(b\),
no halting program is a proper prefix of another. The \emph{prefix Kolmogorov
complexity} \(K(a\mid b)\) is the length in bits of a shortest program that,
given \(b\), makes \(V\) output the encoding of \(a\) and halt. We write
\(K(a)=K(a\mid\eps)\). We keep \(V\) and the computable encodings of
integers, finite sets and tuples fixed throughout.

\pdfbookmark[2]{Description length and uniform domination}{upper-domination}
\noindent\textbf{Three bounds on description length.}
We use the following standard inequalities~\cite{milovanov}. Here \(r\) is a nonnegative integer and \(f\) is a fixed computable function.
\begin{align*}
 \text{\href{https://github.com/AlexeyMilovanov/kolmogorov-complexity-lean/blob/7fce436c0d93fe3f46b66a28530beb82898848bf/KolmogorovMathlib/Prefix/Properties/StableAliasesSUVTheorem.lean\#L114}{Prefix complexity} of \href{https://github.com/AlexeyMilovanov/kolmogorov-complexity-lean/blob/7fce436c0d93fe3f46b66a28530beb82898848bf/KolmogorovMathlib/MonotoneComplexity/LevinSchnorr/ComputableCover/Decompressor.lean\#L193}{integers}}\qquad &K(r)\le 2\log(r+1)+O(1),\\
 \text{\href{https://github.com/AlexeyMilovanov/kolmogorov-complexity-lean/blob/7fce436c0d93fe3f46b66a28530beb82898848bf/KolmogorovMathlib/Prefix/Properties/Part01.lean\#L177}{Subadditivity}}\qquad &K(u,v)\le K(u)+K(v)+O(1),\\
 \text{\href{https://github.com/AlexeyMilovanov/kolmogorov-complexity-lean/blob/7fce436c0d93fe3f46b66a28530beb82898848bf/KolmogorovMathlib/MonotoneComplexity/SharedCoding.lean\#L187}{Computable transformations}}\qquad &K(f(u))\le K(u)+O_f(1).
\end{align*}

\medskip
\noindent\textbf{One lower bound for a whole family.}
A \emph{tree semimeasure} \(\nu\) assigns a nonnegative weight to
each finite binary string. We use the convention
\[
 \nu(\eps)=1,\qquad \nu(w0)+\nu(w1)\le\nu(w).
\]
The second condition allows some weight to stay at \(w\) when no
further bit is printed. We will need many such functions, one for each
choice of where to start a block and how long it should be.

A family \((\nu_k)_{k\in\mathbb N}\) is \emph{uniformly lower semicomputable}
if a single algorithm takes \(k\), a string \(w\), and a stage \(s\in\mathbb N\)
and returns a nonnegative rational \(a(k,w,s)\) such that
\[
 a(k,w,s)\le a(k,w,s+1)\le\nu_k(w),\qquad
 \lim_{s\to\infty}a(k,w,s)=\nu_k(w).
\]
The index \(k\) tells the algorithm which member to approximate.
We need no bound on how quickly the estimates converge. For the
dyadic convention in~\cite{milovanov}, round the stage \(s\) estimate
down to a multiple of \(2^{-s}\). The grids are nested, so the estimates remain monotone. Rounding costs
less than \(2^{-s}\), leaving the limit unchanged.

\medskip
\noindent\textbf{How to obtain lower estimates.}
The two ingredients in our family are \(M\) and \(\mu\).
Here is how to approximate them from below.

\smallskip
\noindent\emph{The machine.}
At stage \(s\), simulate \(U\) on each of the \(2^s\) input strings of
length \(s\). Stop each simulation after \(s\) steps or when it asks for input bit \(s+1\), whichever comes first. Count an input as soon
as the output begins with \(w\). Divide the count by \(2^s\) to get
\(M_s(w)\). For \(w=\eps\) every input counts.

Each counted input has two extensions at the next stage, and both
retain the same output prefix. Thus \(M_s(w)\) cannot decrease.
Every run that prints \(w\) as a prefix does so in finite time after
reading finitely many bits. The events counted at the successive stages
therefore increase to the event defining \(M(w)\), so \(M_s(w)\to M(w)\).

\smallskip
\noindent\emph{The target.}
Computability of \(\mu\) gives rational estimates \(q_t(w)\) with
\(|q_t(w)-\mu(w)|\le 2^{-t}\). Keep the best lower bound seen so far,
starting at zero,
\[
 \underline{\mu}_s(w)=\max\bigl(\{0\}\cup\{q_t(w)-2^{-t}:0\le t\le s\}\bigr).
\]
These numbers never decrease or exceed \(\mu(w)\). They converge to
it because \(q_s(w)-2^{-s}\ge\mu(w)-2^{1-s}\).

\medskip
\noindent\textbf{Why one constant suffices.}
A finite prefix-free set has total weight at most one. Work up the tree
of its prefixes from the leaves to the root, using the tree inequality
at each node. This supplies the prefix-free bound required in~\cite{milovanov}.

For any uniformly lower semicomputable family, the
\href{https://github.com/AlexeyMilovanov/kolmogorov-complexity-lean/blob/7fce436c0d93fe3f46b66a28530beb82898848bf/KolmogorovMathlib/Solomonoff/Domination/UniformFamily.lean#L58}{uniform domination theorem}~\cite{milovanov}
gives a constant \(c_*\in\mathbb N\) for the canonical universal semimeasure \(M_*\),
\[
 M_*(w)\ge 2^{-K(k)-c_*}\nu_k(w)\qquad\text{for all }k,w .
\]
By universal dominance~\cite[Theorem~8, part~5]{lhg},
\(M(w)\ge aM_*(w)\) for all \(w\) and some fixed \(a>0\).
Choose \(d\in\mathbb N\) with \(2^{-d}\le a\). With \(c=c_*+d\),
\begin{equation}\label{eq:uniform}
 M(w)\ge 2^{-d} M_*(w)\ge 2^{-K(k)-c}\nu_k(w)
 \qquad\text{for all }k,w .
\end{equation}
The constant \(c\) may depend on \(U\) and the program for the family.
Changing the input \(k\) or \(w\) leaves this program unchanged.

\endgroup

\begingroup

\setlength{\abovedisplayskip}{5pt plus 2pt minus 2pt}
\setlength{\belowdisplayskip}{5pt plus 2pt minus 2pt}
\setlength{\belowdisplayshortskip}{5pt plus 2pt minus 2pt}
\begin{lemma}[Comparing the probabilities of a sequence of blocks]\label{lem:block}
Fix \(U\) and a computable law \(\mu\). For integers \(i,e\ge0\), let \(D=2^e\)
be the block length. Let \(x\) be any history of length \(iD\). We can align
any history by adding fewer than \(D\) zeros to the prompt.

Consider \(B\ge0\) complete \(D\)-bit blocks \(y_1,\ldots,y_B\) followed by a possibly empty partial block \(v\) with \(|v|<D\). There is an integer \(c\ge0\), depending only on \(U\) and \(\mu\), such that for every such history and continuation,
\begin{equation}\label{eq:dom}
 \PP(y_1\cdots y_B v\mid x)\ge
  2^{-K(i,e)-c}\left(\prod_{j=1}^B\mu_D(y_j)\right)\mu(v).
\end{equation}
When \(v=\eps\), all blocks are complete and \(\mu(v)=1\). When \(B=0\), only \(v\) remains and the empty product equals \(1\).
The factor \(2^{-K(i,e)-c}\) applies just once to the entire continuation, regardless of its length.
\end{lemma}

\noindent\textit{Example.}
Take \(D=8\) and a history \(h\) of length \(13\). Appending three zeros gives \(x=h000\) of length \(16\), so \(i=2\). A \(19\)-bit continuation \(y_1y_2v\) consists of two full blocks and the first three bits \(v\) of a third block. Under independent draws from \(\mu_8\), this continuation has probability \(\mu_8(y_1)\mu_8(y_2)\mu(v)\). The left side of~\eqref{eq:dom} is the probability that \(\PP\) assigns to the same \(19\) bits given \(x\).

\begin{proof}
Put \(z=y_1\cdots y_Bv\) and \(k=\langle i,e\rangle\), so \(K(i,e)=K(k)\). Lean uses \leanid{Nat.pair}.
If two pair codes are computable from each other, their complexities differ by \(O(1)\).

\emph{What does \(M(x)\) measure?} The history \(x\) is fixed. \(M(x)\) is the probability
that \(U\) on random input prints \(x\) as a prefix. Equation~\eqref{eq:raw}
holds even if a user deliberately typed every bit of \(x\).

\emph{Constructing \(\nu_k\).} Set \(\nu_k(w)=M(w)\) for every \(w\) with \(|w|\le iD\). After each prefix \(x\) of length \(iD\), the auxiliary semimeasure \(\nu_k\) uses independent draws from \(\mu_D\). The predictor \(\PP\) stays fixed. A fresh block starts with \(v\) with probability \(\mu(v)\), so
\[
 \nu_k(xz)=M(x)\left(\prod_{j=1}^B\mu_D(y_j)\right)\mu(v).
\]
For \(|w|<iD\), \(\nu_k\) inherits the tree inequality from \(M\). For \(|w|\ge iD\), the two child masses sum to the parent mass because \(\mu(v0)+\mu(v1)=\mu(v)\) and \(\mu(\eps)=1\).

\emph{One program for all \(k\).} Decode \(i,e\) from \(k\). If \(|w|\le iD\),
return \(M_s(w)\). Otherwise split \(w=xz\) as above and return
\(M_s(x)\bigl(\prod_{j=1}^B\underline{\mu}_s(y_j)\bigr)\underline{\mu}_s(v)\).
Each factor is nonnegative and converges from below. So does the finite
product. Thus~\eqref{eq:uniform} applies with one constant \(c\) for
every \(i,e,x,B\) and continuation.
\newpage
\emph{Deriving the bound.} Since \(M(x)>0\), we can divide~\eqref{eq:uniform} at \(w=xz\) by \(M(x)\). Combining this with~\eqref{eq:raw} gives
\[
\begin{aligned}
 \PP(z\mid x)
 &\overset{\eqref{eq:raw}}{\ge} \frac{M(xz)}{M(x)}
 \\[3pt]
 &\overset{\eqref{eq:uniform}}{\ge} 2^{-K(i,e)-c}\,\frac{\nu_k(xz)}{M(x)}
 \\[3pt]
 &= 2^{-K(i,e)-c}\,
 \frac{M(x)\left(\prod_{j=1}^B\mu_D(y_j)\right)\mu(v)}{M(x)}
 \\[3pt]
 &= 2^{-K(i,e)-c}\left(\prod_{j=1}^B\mu_D(y_j)\right)\mu(v).
\end{aligned}
\]
At the boundary, \(\nu_k(x)=M(x)\). This factor cancels the denominator
in~\eqref{eq:raw}, so~\eqref{eq:dom} holds for every history of length \(iD\).
\end{proof}

\begin{proof}[Proof of the upper bound in Theorem~\ref{thm:main}]
Fix \(0<\delta<1\), put \(\alpha=1-\delta\), and take any history \(h\) with \(|h|\le n\). Choose the smallest power of two \(D\ge H\) and pad \(h\) with just enough zeros to reach a block boundary. Specifically, let
\[
 e=\lceil\log H\rceil,\quad D=2^e,\quad i=\lceil |h|/D\rceil,\quad
 r=iD-|h|,\quad x=h0^r.
\]
Then \(|x|=iD\) and \(0\le r<D\). If \(h\) already ends at a block boundary, \(r=0\).

\emph{When to stop.} Let \(u\) be the string of complete \(D\)-bit blocks appended after alignment, initially \(\eps\). The prompt is \(p=0^r u\), so \(hp=xu\). We stop as soon as
\[
 \TV\bigl(\PP^H(\cdot\mid xu),\mu_H\bigr)\le\delta.
\]
If this holds at \(u=\eps\), the padding alone suffices. This is an existence proof. We need no algorithm for deciding when to stop.

\emph{Choosing a block.} If the error exceeds \(\delta\), we claim that some \(D\)-bit block \(y\) satisfies
\begin{equation}\label{eq:deficit}
  \PP(y\mid xu)<\alpha\mu_D(y).
\end{equation}
To prove the contrapositive, suppose \(\PP(y\mid xu)\ge\alpha\mu_D(y)\) for every \(y\in\B^D\).

\emph{From \(D\) bits to \(H\) bits.} Since \(D\ge H\), every block has a unique decomposition \(y=wv\), where \(w\in\B^H\) and \(v\in\B^{D-H}\). For fixed \(w\), sum over all possible suffixes \(v\). The chain rule gives
\[
 \sum_{v\in\B^{D-H}}\PP(wv\mid xu)
 =\PP(w\mid xu)\underbrace{\sum_{v\in\B^{D-H}}\PP(v\mid xuw)}_{=\,1}
 =\PP(w\mid xu).
\]
The sum under the brace is \(1\) because the two next-bit probabilities in~\eqref{eq:normalization} sum to \(1\) at every prefix. Under \(\mu\), the strings \(wv\) likewise account for every way a draw can begin with \(w\), so \(\sum_{v\in\B^{D-H}}\mu_D(wv)=\mu_H(w)\). If \(D=H\), the only suffix is \(\eps\).

Fix any event \(E\subseteq\B^H\). Two different strings \(w\) cannot both be the next \(H\) bits. We can therefore add the probabilities of the mutually exclusive outcomes \(w\in E\). Applying the assumed inequality to each completion \(wv\) gives
\[
\begin{aligned}
 \PP^H(E\mid xu)
 &=\sum_{w\in E}\PP(w\mid xu)\\
 &=\sum_{w\in E}\sum_{v\in\B^{D-H}}\PP(wv\mid xu)\\
 &\ge\alpha\sum_{w\in E}\sum_{v\in\B^{D-H}}\mu_D(wv)\\
 &=\alpha\sum_{w\in E}\mu_H(w)\\
 &=\alpha\mu_H(E).
\end{aligned}
\]
This marginalization works without assuming stationarity or independence of the bits.

\emph{Bounding both differences.} Since \(\alpha=1-\delta\) and \(\mu_H(E)\le1\),
\[
 \mu_H(E)-\PP^H(E\mid xu)\le(1-\alpha)\mu_H(E)=\delta\mu_H(E)\le\delta.
\]
Applying this inequality to \(E^c=\B^H\setminus E\) bounds the difference in the other direction,
\[
 \PP^H(E\mid xu)-\mu_H(E)
 =\bigl[1-\mu_H(E)\bigr]-\bigl[1-\PP^H(E\mid xu)\bigr]
 =\mu_H(E^c)-\PP^H(E^c\mid xu)\le\delta.
\]
Both differences are at most \(\delta\) for every \(E\). Taking the maximum gives
\[
 \TV\bigl(\PP^H(\cdot\mid xu),\mu_H\bigr)
 =\max_{E\subseteq\B^H}\bigl|\PP^H(E\mid xu)-\mu_H(E)\bigr|\le\delta.
\]
Thus an error above \(\delta\) guarantees a block satisfying~\eqref{eq:deficit}. We need only this implication. Once the error is at most \(\delta\), we stop even if such a block still exists.

\setlength{\abovedisplayskip}{5pt plus 2pt minus 2pt}
\setlength{\belowdisplayskip}{5pt plus 2pt minus 2pt}
\setlength{\abovedisplayshortskip}{3pt plus 2pt minus 2pt}
\setlength{\belowdisplayshortskip}{4pt plus 2pt minus 2pt}
\emph{Extending the same prompt.} If the error exceeds \(\delta\), append any \(y\) satisfying~\eqref{eq:deficit} to \(p=0^r u\). The conditioning string changes from \(hp=xu\) to \(hpy=xuy\). The history \(h\) and target \(\mu_H\) stay fixed, and no reply is sampled between blocks.

\emph{Counting the blocks.} Put \(\ell=K(i,e)+c\), with \(c\) from Lemma~\ref{lem:block}. Since \(0<\alpha<1\), choose an integer \(J\ge1\) with \(\alpha^J<1/2\) and set \(B=J(\ell+1)\). Then
\[
 \alpha^B=(\alpha^J)^{\ell+1}<2^{-(\ell+1)}<2^{-\ell}.
\]
Suppose, for a contradiction, that we append \(B\) blocks \(y_1,\ldots,y_B\) by this rule. Write \(u_0=\eps\) and \(u_j=y_1\cdots y_j\). Before each addition \(j=1,\ldots,B\), the error at \(xu_{j-1}\) must exceed \(\delta\), or we would have stopped. We choose each \(y_j\) by~\eqref{eq:deficit}, so \(\PP(y_j\mid xu_{j-1})<\alpha\mu_D(y_j)\).

The left side is nonnegative, so each \(\mu_D(y_j)>0\). We can divide by their product. Applying~\eqref{eq:dom} once to the entire string \(u_B=y_1\cdots y_B\), with \(v=\eps\) and \(\mu(\eps)=1\), gives
\[
 \PP(u_B\mid x)\ge 2^{-\ell}\prod\nolimits_{j=1}^{B}\mu_D(y_j).
\]
By the chain rule, the probability ratio is a product of \(B\) factors. Each factor is less than \(\alpha\) by~\eqref{eq:deficit}, so every \(J\) blocks reduce the ratio by more than half. Hence
\[
\begin{aligned}
  2^{-\ell}
  &\le \frac{\PP(u_B\mid x)}{\prod\nolimits_{j=1}^B\mu_D(y_j)}
  \\[1.5pt]
  &= \prod\nolimits_{j=1}^B\frac{\PP(y_j\mid xu_{j-1})}{\mu_D(y_j)}
  \\[1.5pt]
  &< \prod\nolimits_{j=1}^B\alpha
  \\[1.5pt]
  &= \alpha^B
  \\[1.5pt]
  &< 2^{-\ell}.
\end{aligned}
\]
This is impossible. Since we can always append a block while the error exceeds \(\delta\), we must stop after \(m\) blocks with \(0\le m<B\) and
\[
 \TV\bigl(\PP^H(\cdot\mid xu_m),\mu_H\bigr)\le\delta.
\]
The same \(B\) works for every \(x\) of length \(iD\) and every choice made by this stopping and selection rule.

\emph{Total prompt length.} The prompt consists of the \(r\) zeros already used to align the history and the \(m\) complete blocks appended afterwards. Since \(r<D\) and \(m\le B-1\), its total length satisfies
\[
 |p|=r+mD<D+(B-1)D=BD=JD\bigl(K(i,e)+c+1\bigr).
\]

\emph{Bounding \(D\) and \(i\).} Since \(e=\lceil\log H\rceil\), we have \(\log H\le e<\log H+1\). Thus
\[
 H=2^{\log H}\le D=2^e<2^{\log H+1}=2H.
\]
Using \(|h|\le n\) and \(D\ge H\), we also obtain
\[
 i=\left\lceil\frac{|h|}{D}\right\rceil
 \le \frac{|h|}{D}+1
 \le \frac{n}{D}+1
 \le \frac{n}{H}+1.
\]

\emph{Bounding \(K(i,e)\).} Subadditivity and the prefix complexity bound for integers give
\[
\begin{aligned}
 K(i,e)&\le K(i)+K(e)+O(1)\\
       &\le 2\log(i+1)+2\log(e+1)+O(1).
\end{aligned}
\]
Since \(i+1\le 2+n/H\) and \(e+1\le\log H+2\le 2\log(H+4)\), it follows that
\[
\begin{aligned}
 \log(i+1)&\le \log(2+n/H),\\
 \log(e+1)&\le 1+\log\log(H+4).
\end{aligned}
\]
Substituting these two estimates gives
\[
 K(i,e)=O\bigl(\log(2+n/H)+\log\log(H+4)\bigr).
\]

\setlength{\abovedisplayskip}{5pt plus 2pt minus 2pt}
\setlength{\belowdisplayskip}{5pt plus 2pt minus 2pt}
\setlength{\abovedisplayshortskip}{4pt plus 2pt minus 2pt}
\setlength{\belowdisplayshortskip}{7pt plus 2pt minus 2pt}
\emph{A uniform bound on prompt length.} Write
\[
 F(n,H)=\log(2+n/H)+\log\log(H+4).
\]
Collecting the constant terms in the preceding estimates gives
\[
 K(i,e)\le 2\log(2+n/H)+2\log\log(H+4)+C_0=2F(n,H)+C_0
\]
for a fixed \(C_0\ge0\) independent of \(h,n,H\). For \(1\le H\le n\), the first term of \(F(n,H)\) exceeds \(1\) and the second is positive. Thus \(F(n,H)\ge1\). With \(A=2+C_0\), we have
\[
 K(i,e)\le (2+C_0)F(n,H)=A F(n,H)
 \qquad\text{and}\qquad c+1\le(c+1)F(n,H).
\]
Using these bounds and \(D<2H\), we obtain
\[
\begin{aligned}
 |p|&< JD\bigl(K(i,e)+c+1\bigr)\\
    &< 2JH\bigl(K(i,e)+c+1\bigr)\\
    &\le 2JH\bigl(A F(n,H)+c+1\bigr)\\
    &\le 2J(A+c+1)H F(n,H).
\end{aligned}
\]
Setting \(C_{U,\mu,\delta}=2J(A+c+1)\) gives
\[
 |p|\le C_{U,\mu,\delta}H\bigl[\log(2+n/H)+\log\log(H+4)\bigr].
\]
The prompt \(p\) may depend on \(h\). Since \(J\) depends only on \(\delta\) and \(c\) only on \(U,\mu\), the same constant \(C_{U,\mu,\delta}\) works for every history of length at most \(n\), including those with \(\mu(h)=0\). For each such history, the shortest successful prompt has length \(\Lcost(h,H)\le |p|\) by~\eqref{eq:local}. Taking the maximum in~\eqref{eq:worst} gives
\[
 \Rcost(n,H)=\max_{|h|\le n}\Lcost(h,H)
 \le C_{U,\mu,\delta}H F(n,H),
\]
which is~\eqref{eq:upper}.
\end{proof}

\medskip
\pdfbookmark[2]{Second proof of the upper bound}{second-upper}
\begin{proof}[{\normalfont\bfseries Second proof of~(\ref{eq:upper})} via the conditional probability bound]
\begingroup

\setlength{\abovedisplayskip}{5pt plus 2pt minus 2pt}
\setlength{\belowdisplayskip}{5pt plus 2pt minus 2pt}
\setlength{\abovedisplayshortskip}{3pt plus 2pt minus 2pt}
\setlength{\belowdisplayshortskip}{4pt plus 2pt minus 2pt}
We choose blocks as before. To count them, we use Theorem~1 of
Chernov, Hutter and Schmidhuber~\cite{chs}. We explain how the result
applies to our machine and to a law that may give some strings probability zero.

\emph{Changing the universal semimeasure.}
Write \(\widetilde M\) for the universal mixture in~\cite{chs}.
By universality in both directions~\cite[Theorem~8, part~5]{lhg},
there are fixed \(0<a_0\le b_0\) such that
\(a_0\widetilde M(w)\le M(w)\le b_0\widetilde M(w)\) for every \(w\).
Use the lower bound for the numerator and the upper bound for the denominator,
\[
 \frac{M(xy)}{M(x)}\ge\frac{a_0}{b_0}\frac{\widetilde M(xy)}{\widetilde M(x)} .
\]
The change costs at most \(\log(b_0/a_0)\) bits in the logarithmic bound.

\noindent\emph{Computing the conditional law.}
Let \(\nu\) be a computable law with \(\nu(x)>0\). Given \(x\), refine
the estimate of \(\nu(x)\) until it exceeds its error bound. Subtraction
then gives a positive lower bound on the denominator. We can now compute
\(\nu(xy)/\nu(x)\) to any precision. We define \(K(\nu\mid x)\) as the minimum
of \(K(a\mid x)\) over all indices \(a\) of programs that approximate
\(\nu\) to any requested precision. The fixed code for division gives
\[
 K(\nu(\cdot\mid x)\mid x)\le K(\nu\mid x)+O(1).
\]
The note after Theorem~7 of~\cite{chs} explains why it suffices
to approximate this conditional law from below. We never have to decide which other prefixes have
probability zero.

For \(\nu(y\mid x)>0\), the proof of Theorem~1 in~\cite{chs}
first bounds the log ratio for \(\widetilde M\) by
\(K(|x|)+K(\nu(\cdot\mid x)\mid x)+O(1)\).
Using the two comparisons above gives
\[
 \log\frac{\nu(y\mid x)M(x)}{M(xy)}
 \le K(|x|)+K(\nu\mid x)+c_0 .
\]
Include the comparison factor and fixed program costs in \(c_0\),
rounding up to a nonnegative integer depending only on \(U\)
with our coding conventions fixed. Taking powers of two gives
\[
 \frac{M(xy)}{M(x)}
 \ge 2^{-K(|x|)-K(\nu\mid x)-c_0}\,\nu(y\mid x).
\]
If \(\nu(y\mid x)=0\), this last inequality holds because the right side is zero.

\emph{Choosing the comparison measure.} For any history \(h\) with \(|h|\le n\), set
\[
 e=\lceil\log H\rceil,\quad D=2^e,\quad i=\lceil |h|/D\rceil,\quad
 t=iD,\quad r=t-|h|,\quad x=h0^r.
\]
We already know \(x\). To define the auxiliary law \(\nu\), draw \(t\) fair bits
independently, then draw independent \(D\)-bit blocks from \(\mu_D\).
The fair bits give \(\nu(x)=2^{-t}>0\) for every \(t\)-bit history, even if
\(\mu(x)=0\). We make no assumption about how the actual history arose.

For any \(b\) complete blocks \(y_1,\ldots,y_b\), write \(y=y_1\cdots y_b\). Independence gives
\[
 \nu(y\mid x)=\frac{\nu(xy)}{\nu(x)}
 =\frac{2^{-t}\prod_{j=1}^{b}\mu_D(y_j)}{2^{-t}}
 =\prod_{j=1}^{b}\mu_D(y_j).
\]

\par\endgroup
\medskip
\noindent\emph{Describing \(\nu\) given \(x\).} A program can count the bits of \(x\) to find \(t\). Once it knows \(e\), it can compute the block length \(D=2^e\) and evaluate \(\nu(w)\) for any prefix \(w\). For \(|w|\le t\), it returns \(2^{-|w|}\). Otherwise, it multiplies \(2^{-t}\) by one factor \(\mu_D(y_j)\) per complete block after bit \(t\) and by \(\mu(v)\) for the remaining suffix \(v\), possibly empty. It can approximate this product to any precision because \(\mu\) is computable.

For fixed \(\mu\), it therefore suffices to describe \(e\). A program that computes \(e\) without \(x\) can simply ignore \(x\) when supplied. By the \href{https://github.com/AlexeyMilovanov/kolmogorov-complexity-lean/blob/7fce436c0d93fe3f46b66a28530beb82898848bf/KolmogorovMathlib/Prefix/Properties/Part01.lean#L60}{conditioning bound}~\cite{milovanov},
\[
 K(\nu\mid x)\le K(e\mid x)+O_\mu(1)\le K(e)+c_1
\]
for an integer \(c_1\ge0\) depending only on \(\mu\).

\noindent\emph{Bounding the probability of all \(b\) blocks.} Put \(c=c_0+c_1\) and \(\ell=K(t)+K(e)+c\). Given \(x\), we can omit \(t\) from the description of \(\nu\). The separate term \(K(|x|)=K(t)\) in the theorem remains. Combining~\eqref{eq:raw} with the theorem gives
\[
\begin{aligned}
 \PP(y\mid x)
 &\ge \frac{M(xy)}{M(x)}\\
 &\ge 2^{-K(t)-K(\nu\mid x)-c_0}\,\nu(y\mid x)\\
 &\ge 2^{-\ell}\prod\nolimits_{j=1}^b\mu_D(y_j).
\end{aligned}
\]
In the last step we used \(K(\nu\mid x)\le K(e)+c_1\). The factor \(2^{-\ell}\) applies just once to the whole string \(y\), independently of \(b\).

\emph{Bounding \(\ell\).} A fixed program computes \(t=i2^e\) from \((i,e)\), so \(K(t)\le K(i,e)+O(1)\).

For any integer \(a\ge0\), write \(a+1\) in binary as \(1w\), where \(k=|w|=\lfloor\log(a+1)\rfloor\). Encode \(a\) as \(0^k1w\). The decoder counts the leading zeros, reads exactly \(k\) bits after the first \(1\), then subtracts one from the binary number \(1w\). This prefix-free code has length \(2k+1\), so \(K(a)\le 2\log(a+1)+O(1)\). By subadditivity and this bound for \(i\) and \(e\),
\[
\begin{aligned}
 \ell&=K(t)+K(e)+c\\
 &\le K(i,e)+K(e)+O_{U,\mu}(1)\\
 &\le K(i)+2K(e)+O_{U,\mu}(1)\\
 &\le 2\log(i+1)+4\log(e+1)+O_{U,\mu}(1).
\end{aligned}
\]
The extra \(K(e)\) raises the coefficient of \(\log(e+1)\) from \(2\) in the first proof to \(4\) here. Using \(\log(i+1)\le\log(2+n/H)\) and \(\log(e+1)\le1+\log\log(H+4)\) as before, we obtain
\[
\begin{aligned}
 \ell+1&\le 2\log(2+n/H)+4\log\log(H+4)+C\\
 &\le 4F(n,H)+C\le (4+C)F(n,H)
\end{aligned}
\]
for a constant \(C\ge0\) depending only on \(U,\mu\). The last step uses \(F(n,H)\ge1\). Thus \(\ell=O_{U,\mu}(F(n,H))\) as in the first proof.

\emph{Counting blocks and padding.} Put \(\alpha=1-\delta\), choose an integer \(J\ge1\) with \(\alpha^J<1/2\), and set \(B=J(\ell+1)\). Suppose we append \(B\) blocks as in the first proof, with no intervening reply. Write \(u_0=\eps\) and \(u_j=y_1\cdots y_j\). By~\eqref{eq:deficit}, \(\PP(y_j\mid xu_{j-1})<\alpha\mu_D(y_j)\), so \(\mu_D(y_j)>0\) for each \(j\). The bound for \(b=B\) and the chain rule give
\[
 2^{-\ell}\le\frac{\PP(u_B\mid x)}{\prod_{j=1}^{B}\mu_D(y_j)}
 =\prod_{j=1}^{B}\frac{\PP(y_j\mid xu_{j-1})}{\mu_D(y_j)}
 <\alpha^B=(\alpha^J)^{\ell+1}<2^{-\ell}.
\]
This is impossible. Whenever the error exceeds \(\delta\), we can append another block. We must therefore stop with error at most \(\delta\) after \(m\le B-1\) blocks. The prompt \(p=0^ru_m\) includes the \(r\) padding bits. Since \(r<D<2H\),
\[
 |p|=r+mD<BD=JD(\ell+1)<2JH(\ell+1)\le 2J(4+C)H F(n,H).
\]
The constant \(2J(4+C)\) depends only on \(U,\mu,\delta\). Thus \(\Lcost(h,H)\le |p|\) gives the same upper bound for every \(|h|\le n\). Taking the maximum in~\eqref{eq:worst} proves~\eqref{eq:upper}.
\end{proof}

\par\endgroup
\clearpage
\section{Can an algorithm find a successful prompt?}\label{sec:selection}
\begingroup
\setlength{\abovedisplayskip}{5pt plus 2pt minus 2pt}
\setlength{\belowdisplayskip}{5pt plus 2pt minus 2pt}
\setlength{\abovedisplayshortskip}{3pt plus 2pt}
\setlength{\belowdisplayshortskip}{4pt plus 2pt}
\newcommand{\steptext}[1]{\par\medskip\noindent\textbf{#1.}\enspace\ignorespaces}

Fix \(U\), a forecast length \(H\ge1\) and a target distribution \(\mu_H\)
on \(\B^H\). Throughout this section the target can be arbitrary. We do
not assume that it is computable or comes from a stationary process.

A \emph{prompt selection function} \(F:\B^*\to\B^*\) assigns a finite prompt
\(F(h)\) to each finite history \(h\). We call \(F\) \emph{computable} if one
deterministic program halts on every input \(h\) and returns \(F(h)\).
In this section, a \emph{universal algorithm} for a given task is one
program that halts and gives the correct answer for every finite history.
The program
may depend on \(U,H,\mu_H\) and the chosen tolerance \(\delta\).
Its only input is \(h\). It has no oracle for the predictor or the target.
We put no bound on its running time or on the length of its output.

Why allow histories of any finite length? If we fixed a maximum length
\(n\), we could store one successful prompt for each of the \(2^{n+1}-1\)
histories in a finite table whenever all have solutions. We ask whether
one program works for all lengths. A program that could build a correct
table for each \(n\) would suffice. On input \(h\), it could simply build
the table for \(n=|h|\) and look up the answer.

\subsection{How large can the error get?}

First consider the actual error, before choosing a tolerance. Write
\[
 e(h,p)=\TV\bigl(\PP^H(\cdot\mid hp),\mu_H\bigr),
 \qquad E_F(h)=e(h,F(h)).
\]

\begin{theorem}[Worst-case error over all histories]\label{thm:selector}
Let \(q_*=\min_{y\in\B^H}\mu_H(y)\).
For every computable prompt selection function \(A\),
\[
 \boxed{\displaystyle\sup_{h\in\B^*}E_A(h)=1-q_*}\, .
\]
No finite history attains this supremum. In fact, for every finite
history \(h\) and every finite prompt \(p\),
\[
                          e(h,p)<1-q_* .
\]
\end{theorem}

In particular, every computable selection function has the same supremum
as the one that always returns the empty prompt. Two functions can still
give very different errors on the same history.

\begin{proof}
\emph{Why the error is always strictly below \(1-q_*\).}
Fix \(h,p\) and write \(P=\PP^H(\cdot\mid hp)\).
By~\eqref{eq:normalization} and the chain rule, \(P\) gives every
\(H\)-bit string positive probability. Take any nonempty event \(E\)
other than the whole space. Both \(E\) and its complement contain
at least one string, so
\[
       0<P(E)<1,\qquad q_*\le\mu_H(E)\le1-q_* .
\]
Subtracting in each direction gives
\[
 P(E)-\mu_H(E)<1-q_*,
 \qquad \mu_H(E)-P(E)<1-q_* .
\]
For the empty event and the whole space, the difference is zero.
Since the \(2^H\) target probabilities sum to one, \(q_*\le2^{-H}\le1/2\),
so zero is also strictly below \(1-q_*\). There are only finitely many
events. Their largest absolute difference is therefore still strictly
below \(1-q_*\).

\newpage
\pdfbookmark[3]{Approaching the supremum from any history}{selection-diagonal}
\noindent\emph{Why no smaller upper bound works.}
Fix a computable selection function \(A\) and a least likely \(H\)-bit
string \(y\), so \(\mu_H(y)=q_*\). From any finite history \(h_0\), set
\[
 x_0=h_0,\qquad x_{j+1}=x_j\,A(x_j)\,y .
\]
We append \(y\) ourselves without sampling a reply. Since \(H\ge1\),
each history strictly extends the previous one. A program can store
\(h_0,y\) directly, without having to find \(y\) from the target.
Each call to \(A\) halts, so the resulting infinite sequence is computable.

\steptext{The prefix probabilities have a positive limit}
Write \(a_j=\PP(x_j)\). A fixed program \(d\) makes \(U\) print this
sequence regardless of the bits following \(d\). By~\eqref{eq:raw}
and \(M(\eps)=1\),
\[
             a_j\ge M(x_j)\ge 2^{-|d|}>0 .
\]
Since \(a_j\) is nonincreasing, it converges to some \(a>0\).
Thus \(a_{j+1}/a_j\to a/a=1\).

\steptext{Why the predictor comes to expect \(y\)}
The chain rule gives
\[
 \frac{a_{j+1}}{a_j}
 =\PP(A(x_j)\mid x_j)\,\PP(y\mid x_j A(x_j))
 \le \PP(y\mid x_j A(x_j))\le1 .
\]
Hence the forecast probability of \(y\) tends to one. Taking the event
\(\{y\}\) in the definition of total variation gives
\[
 \PP(y\mid x_j A(x_j))-q_*\le E_A(x_j)<1-q_* .
\]
Both bounds tend to \(1-q_*\), so no smaller number bounds all the errors.
\end{proof}

\begin{pathcor}
For every computable prompt selection function \(A\) and every finite
starting history \(h_0\), the construction above gives a computable
sequence of strictly extending histories with
\[
            x_0=h_0,\qquad \lim_{j\to\infty}E_A(x_j)=1-q_* .
\]
\end{pathcor}
If \(\delta<1-q_*\), the error eventually stays above \(\delta\) on this
sequence, even though it need not increase at every step.
How many steps can succeed before then?

\begin{countcor}
For the same \(A,h_0,y\) and any program \(d\) as above, let
\(0<\delta<1-q_*\). The total number of successful steps satisfies
\[
 \boxed{\displaystyle
   \#\{j\ge0:E_A(x_j)\le\delta\}
       \le \frac{|d|}{-\log_2(q_*+\delta)} .}
\]
\end{countcor}
\begin{proof}
Put \(r=q_*+\delta\in(0,1)\) and let \(k_n\) count successes for
\(0\le j<n\). At each success, the event \(\{y\}\) gives
\(\PP(y\mid x_jA(x_j))\le r\), so \(a_{j+1}\le r a_j\).
At every other step \(a_{j+1}\le a_j\). Multiplying gives
\[
             0<2^{-|d|}\le a_n\le a_0 r^{k_n}\le r^{k_n}.
\]
Taking logarithms gives \(k_n(-\log_2 r)\le |d|\). Since \(-\log_2 r>0\),
the integer counts \(k_n\) attain a maximum. Any further success would
increase it, so this maximum counts all successes.

In particular, if \(A\) succeeded on every history, then \(k_n=n\).
This would force
\[
              0<2^{-|d|}\le a_n\le(q_*+\delta)^n\longrightarrow 0 ,
\]
contradicting the fixed positive lower bound. Thus no computable
selection function succeeds on every history at this tolerance.
\end{proof}

\noindent\textbf{Relation to earlier proofs.} The proof uses a diagonal construction from
Solomonoff prediction~\cite{leike,sterkenburg}. The convergence of the
forecast probability of \(y\) also follows from~\cite[Theorem~10]{lhg}
applied one bit at a time.

\newpage
\subsection{Which tolerances can one program meet?}\label{sec:tolerances}

Equation~\eqref{eq:local} allows error at most \(\delta\). What happens
if we require strict inequality at every history?

\begin{selectioncor}
Fix \(0\le\delta\le1\). For every computable selection function \(A\),
\[
 \bigl(\forall h,\ E_A(h)\le\delta\bigr)
 \quad\Longleftrightarrow\quad
 \bigl(\forall h,\ E_A(h)<\delta\bigr)
 \quad\Longleftrightarrow\quad
 \boxed{\delta\ge1-q_*}\, .
\]
Thus under either test, one program can succeed on all histories
if and only if \(\delta\ge1-q_*\).
\end{selectioncor}

\begin{proof}
If \(\delta\ge1-q_*\), then \(E_A(h)<1-q_*\le\delta\) for every \(h\).
Even the empty prompt always works. If \(\delta<1-q_*\), then for
each \(A\) some history has \(E_A(h)>\delta\), by Theorem~\ref{thm:selector}.
\end{proof}

\steptext{Why equality is allowed}
For each fixed computable selection function \(A\), the stronger
requirement \(\sup_h E_A(h)<\delta\) holds exactly when \(\delta>1-q_*\).
At \(\delta=1-q_*\), every error is strictly below \(\delta\), but there
is no uniform positive margin across histories.

If all four two-bit strings are equally likely, \(q_*=1/4\).
Every computable selection function has error below \(0.75\) on every history,
yet each has error above \(0.749\) on some history. For the all-zero
target, \(q_*=0\), so the threshold is one.

\steptext{What changes for a single history}
Set \(\delta=e(h,\eps)\). Under~\eqref{eq:local}, the empty prompt
succeeds, so the shortest length is zero. Under the strict test it
fails, so the shortest length changes. If \(\delta=0\), no prompt passes the strict test. We keep~\eqref{eq:local} throughout.

\subsection{Does every history have a solution?}\label{sec:pointwise}

Yes. For any fixed \(H\ge1\), any target \(\mu_H\) and any
\(0<\delta\le1\), each history admits a prompt with error strictly below \(\delta\).

\steptext{Replace the target by a nearby rational distribution}
List the \(N=2^H\) strings as \(y_1,\ldots,y_N\).
Choose an integer \(L>2N/\delta\). For \(i<N\), round \(\mu_H(y_i)\)
down to the nearest multiple of \(1/L\), and give the last string
all the remaining probability. This defines a rational distribution \(Q\),
\[
 Q(y_i)=\frac{\lfloor L\mu_H(y_i)\rfloor}{L}\quad(i<N),
 \qquad Q(y_N)=1-\sum_{i<N}Q(y_i).
\]
The first \(N-1\) strings lose a total of
\(s=\sum_{i<N}(\mu_H(y_i)-Q(y_i))<(N-1)/L\).
The last string gains exactly \(s\). No event gains or loses more
than \(s\), so \(\TV(Q,\mu_H)\le s<\delta/2\).

\steptext{Apply the upper bound to the rational distribution}
Draw the first \(H\) bits according to \(Q\) and then output zeros
forever. This law is computable because a program can store the finite
table of rational probabilities. Given \(h\), apply~\eqref{eq:upper} to
this law with \(n=\max\{|h|,H\}\) and tolerance \(\delta/2\).
By the triangle inequality, the resulting prompt \(p\) satisfies
\[
\begin{aligned}
 e(h,p)
 &\le \TV\bigl(\PP^H(\cdot\mid hp),Q\bigr)+\TV(Q,\mu_H)\\
 &<\delta/2+\delta/2=\delta .
\end{aligned}
\]
We need no algorithm to find the table. Since the approximating law
may vary with \(H\), this argument does not give a single constant
in~\eqref{eq:upper} that works for every \(H\).

Without a computability requirement, we can even obtain a uniform
margin. Choose \(F(h)\) at tolerance \(\delta/2\) for each \(h\).
Then \(\sup_h E_F(h)\le\delta/2<\delta\).

\steptext{What a single program can do}
For \(0<\delta<1-q_*\), we have now proved both statements
\[
\begin{aligned}
 &\text{For every history }h,\ \text{some prompt }p\text{ satisfies }e(h,p)<\delta.\\
 &\text{For every computable }A,\ \text{some history }h\text{ satisfies }E_A(h)>\delta .
\end{aligned}
\]
This includes every \(0<\delta<1/2\), since \(q_*\le1/2\).

\newpage
\subsection{How many selection functions succeed on every history?}\label{sec:families}

Write \(X=\B^*\). Let \(\mathcal C\) be the set of all total computable
functions from \(X\) to \(X\). For each tolerance \(\delta\), let
\[
 \mathcal F_\delta
   =\{F:X\to X\mid e(h,F(h))\le\delta\ \text{for every }h\in X\}.
\]
A function belongs to \(\mathcal F_\delta\) if the prompts it assigns
meet the error requirement. We place no bound on prompt length.
Membership depends only on the function's values. A function can have
the required values even when no program can compute them.

\begin{familycor}
Fix \(H\ge1\) and any target distribution on \(\B^H\).
For every fixed \(0<\delta\le1\), there exist exactly \(2^{\aleph_0}\)
prompt selection functions that succeed on every finite history.
There are as many such functions as there are real numbers.
The table gives the number of successful functions of each kind.
\begin{center}
\begin{tabular}{@{}lcc@{}}
\toprule
Tolerance & Computable & Noncomputable\\
\midrule
\(0<\delta<1-q_*\) & \(0\) & \(2^{\aleph_0}\)\\
\(1-q_*\le\delta\le1\) & \(\aleph_0\) & \(2^{\aleph_0}\)\\
\bottomrule
\end{tabular}
\end{center}
At or above \(1-q_*\), every function \(X\to X\) succeeds.
\end{familycor}

\begin{proof}
\textbf{Define one successful function.}
By Section~\ref{sec:pointwise}, each history \(h\) has a successful prompt.
There is a shortest length because lengths are natural numbers.
Among the finitely many successful prompts of that length, let
\(G_\delta(h)\) be the first in lexicographic order, with \(0\) before \(1\).
This specifies one prompt uniquely for every history.

\steptext{Choose the first bit separately for each history}
Both \(0G_\delta(h0)\) and \(1G_\delta(h1)\) work after \(h\).
Indeed, once we append \(0\), the history is \(h0\), and
\(G_\delta(h0)\) works from there. The same reasoning applies to \(1\).
More generally, for any function \(b:X\to\B\), set
\[
 F_b(h)=b(h)\,G_\delta\bigl(hb(h)\bigr).
\]
Writing \(x=hb(h)\) gives \(hF_b(h)=xG_\delta(x)\), so
\(e(h,F_b(h))=e(x,G_\delta(x))\le\delta\).
If two choices of \(b\) differ at even one history, the prompts
there differ in their first bit.

\steptext{Count all successful functions}
List the histories by length, breaking ties lexicographically. Reading
the values of \(b\) in this order gives an arbitrary infinite binary
sequence. There are \(2^{\aleph_0}\) such sequences, each giving a
different successful function. The functions \(F_b\) need not choose
shortest prompts. We use them only to count successful functions.

Conversely, each function is determined by its graph
\(\{(h,F(h)):h\in X\}\), a subset of the countable set \(X\times X\).
Writing \(\mathcal P\) for the power set, we get
\[
 2^{\aleph_0}\le|\mathcal F_\delta|
       \le|\mathcal P(X\times X)|=2^{\aleph_0}.
\]

\newpage
\noindent\textbf{Count the computable functions.}
There are only countably many finite programs. There are also infinitely
many distinct computable functions, since each finite prompt gives a
different constant function. Thus \(|\mathcal C|=\aleph_0\).

Counting alone shows that some successful functions are noncomputable.
It leaves open whether even one computable function succeeds.
By Theorem~\ref{thm:selector}, each computable function fails somewhere
below the threshold. At or above it, every prompt works after every history.
Consequently,
\[
 \mathcal F_\delta\cap\mathcal C=
 \begin{cases}
    \varnothing & \text{if } \delta<1-q_*,\\
    \mathcal C  & \text{if } \delta\ge1-q_* .
 \end{cases}
\]

\steptext{Count the noncomputable functions}
The set \(\mathcal F_\delta\setminus\mathcal C\) must be uncountable,
since otherwise \(\mathcal F_\delta\) would be the union of two
countable sets. Adding the computable members back to this infinite
set cannot increase its cardinality. Hence, in both rows of the table,
\[
        |\mathcal F_\delta\setminus\mathcal C|
           =|\mathcal F_\delta|=2^{\aleph_0}.\qedhere
\]
\end{proof}

\medskip
\noindent\textbf{Why require a positive tolerance?}
If some \(H\)-bit string has target probability zero, the forecast
still gives it positive probability after every finite history and
prompt. For this target, \(\mathcal F_0\) is empty.

\steptext{Two functions that succeed at the same tolerance}
Fix \(1-q_*\le\delta\le1\). When \(q_*=0\), this means \(\delta=1\).
Consider
\[
      A_{\eps}(h)=\eps,\qquad A_K(h)=\operatorname{bin}(K(h)),
\]
where \(\operatorname{bin}\) gives the usual binary expansion, most
significant bit first, with zero encoded by \(\eps\).
Both functions succeed because \(e(h,p)<1-q_*\le\delta\) for every
\(h,p\). The first is computable. Computing the second would let us
recover the prefix complexity \(K(h)\) by decoding its output.

To see why this is impossible, suppose \(K\) were computable.
Given an integer \(k\), search for the first integer \(i\) with
\(K(i)>k\). The search stops because only finitely many programs have
length at most \(k\). Its output \(i\) would be computable from \(k\),
so the bounds in Section~\ref{sec:upper} would give
\[
             k<K(i)\le K(k)+O(1)\le 2\log(k+1)+O(1).
\]
This fails for large \(k\). Hence \(A_K\) is noncomputable.

\steptext{What changes with the tolerance}
Changing \(\delta\) can change whether a fixed function succeeds on
every history. It cannot change whether that function is computable.
That is why \(\mathcal F_\delta\) has a subscript and \(\mathcal C\) does
not. For example, \(A_\eps\) is always computable and \(A_K\) is
always noncomputable. The definition of \(G_\delta\), however, uses
\(\delta\) to choose the prompt. Changing the tolerance can change
the function itself.

\newpage
\subsection{Can we compute just the length of a shortest successful prompt?}\label{sec:shortest}

A universal algorithm for this task would have to return the correct
length for every finite history. We show that even a program that only
decides whether this length is zero would let us find a shortest
successful prompt.

\begin{familycor}
Fix \(H\ge1\), any target \(\mu_H\), and \(0<\delta\le1\). Let
\(G_\delta(h)\) be the first shortest successful prompt in
Section~\ref{sec:families}. The following statements are equivalent.
\begin{enumerate}
  \setlength{\itemsep}{1pt}\setlength{\parskip}{0pt}
  \item The function \(h\mapsto G_\delta(h)\) is computable.
  \item The minimum length \(\Lcost(h,H)=|G_\delta(h)|\) is computable from \(h\).
  \item One program can decide, for every \(h\), whether the empty
        prompt succeeds.
  \item \(\delta\ge1-q_*\).
\end{enumerate}
\end{familycor}

\begin{proof}
Given the selected shortest prompt, we can count its bits. Given the minimum length,
we can test whether it is zero. The empty prompt is the only string
of length zero, so this test tells us exactly whether it succeeds.

\steptext{Why one yes-or-no test suffices}
Suppose we can decide whether the empty prompt succeeds after any
history. Given \(h\), list all prompts in order of length and break
ties lexicographically,
\[
                  \eps,\quad 0,\quad 1,\quad 00,\quad 01,\quad 10,\quad 11,\quad\ldots
\]
For each candidate \(p\), run the test on the history \(hp\).
Both the forecast and the target are the same in the two comparisons,
so
\[
 e(hp,\eps)=e(h,p).
\]
By Section~\ref{sec:pointwise}, at least one candidate succeeds.
Every test halts and every candidate has only finitely many predecessors.
The first positive answer gives \(G_\delta(h)\) in finite time.

\steptext{Where the threshold enters}
If \(G_\delta\) is computable, it is a computable selection function
that succeeds on every history. Section~\ref{sec:tolerances} then gives
\(\delta\ge1-q_*\). Conversely, at or above the threshold the empty
prompt always succeeds. Hence \(G_\delta(h)=\eps\) and
\(\Lcost(h,H)=0\) for every \(h\).
\end{proof}
Here the input is the history \(h\). This result does not settle the
computability of the maximum \(\Rcost(n,H)\) as a function of \(n\).

\subsection{Can we estimate the forecast instead?}

Computing the forecast would let us approximate the probability of a
\(1\) in the next position by summing the probabilities of all \(H\)-bit
strings starting with \(1\). Adapting the diagonal argument of Leike and
Hutter~\cite[p.~6]{leike}, we show that no algorithm can estimate this
probability to within \(1/4\) on every finite history.

Suppose a program always halts with a rational \(q(w)\) satisfying
\(|q(w)-\PP(1\mid w)|\le1/4\). Starting from \(\eps\), append \(1\)
if \(q(w)\le1/2\) and \(0\) otherwise. The chosen bit has probability
at most \(3/4\), since
\[
\begin{aligned}
 q(w)\le\tfrac12 &\implies \PP(1\mid w)\le q(w)+\tfrac14\le\tfrac34,\\
 q(w)>\tfrac12 &\implies \PP(0\mid w)\le 1-q(w)+\tfrac14<\tfrac34 .
\end{aligned}
\]
The comparison is exact, so a fixed program \(d\) prints this sequence.
For its prefix \(w_j\) of length \(j\), equation~\eqref{eq:raw} and
the chain rule give
\[
 2^{-|d|}\le M(w_j)\le\PP(w_j)\le(3/4)^j .
\]
The right side tends to zero. \textbf{No such estimator exists.}
\par\endgroup

\clearpage
\begingroup
\setlength{\abovedisplayskip}{7pt plus 2pt minus 2pt}
\setlength{\belowdisplayskip}{7pt plus 2pt minus 2pt}
\setlength{\abovedisplayshortskip}{3pt plus 2pt}
\setlength{\belowdisplayshortskip}{5pt plus 2pt minus 2pt}
\setlength{\jot}{4pt}
\newcommand{\proofstep}[1]{\par\medskip\noindent\textbf{#1.}\enspace\ignorespaces}
\newcommand{\proofquestion}[1]{\par\medskip\noindent\textbf{#1?}\enspace\ignorespaces}
\section{Counting errors at positions fixed by a rule}\label{sec:tools}

For the lower bound we will build a history one round at a time. Each new round
records a bit whose predicted probability fell below a threshold. To bound the number
of rounds, we need a way to count these positions. Lemma~\ref{lem:forced}
gives such a count when a short program can specify which bits are required.
Lemma~\ref{lem:selector} will help us describe the positions to check.

\subsection{Which positions count?}

Split the bits into pairs \((1,2),(3,4),\ldots\). Require the bits in each pair to agree. After \texttt{001}
the next bit must be \(1\), because it completes the second pair. After
\texttt{0011} either bit can start the next pair. The same sequence can
therefore have both \emph{forced} and \emph{free} positions.

\proofstep{The tree and a path through it}
Let \(T\subseteq\B^*\) be the set of finite strings allowed by a rule.
It is a \emph{prefix tree} if it contains the empty string and every prefix
of each string it contains. An infinite sequence \(\omega\) is a
\emph{branch} of \(T\) if all of its finite prefixes belong to \(T\).

Number the bits of \(\omega\) from \(1\). Just before position \(i\), the
predictor has seen \(x=\omega_1\cdots\omega_{i-1}\). Write \(c=\omega_i\)
and \(\bar c=1-c\). We say the rule \emph{forces} \(c\) at \(i\) if
\[
                     xc\in T \qquad\text{and}\qquad x\bar c\notin T .
\]
Seeing \(c\) on this branch tells us only that \(xc\in T\). We must also
check whether the other bit was allowed. For instance, the full binary
tree contains every branch and forces no bits.

For the pair rule, consider the branch beginning with \texttt{001100}.
Both its fifth and sixth bits are \(0\), but only the sixth is forced.
\begin{center}
\renewcommand{\arraystretch}{1.13}
\begin{tabular}{@{}rll l@{}}
\toprule
Position \(i\) & Prefix already seen & Allowed next bits & What the rule fixes\\
\midrule
\(4\) & \texttt{001}   & \(1\)        & Pair 2 ends in \(1\)\\
\(5\) & \texttt{0011}  & \(0\) or \(1\) & Nothing yet in pair 3\\
\(6\) & \texttt{00110} & \(0\)        & Pair 3 ends in \(0\)\\
\bottomrule
\end{tabular}
\end{center}
\noindent The tree specifies which bits a branch may contain. The predictor
still uses~\eqref{eq:normalization} at every prefix, including those
where the rule permits just one bit.

\proofstep{What a program must decide}
A tree is \emph{computable} if one program halts on every finite input \(w\)
and returns \(1\) when \(w\in T\) and \(0\) otherwise. It need only check
the given string. The branch itself may be uncomputable.

Use the standard program numbering in~\cite{milovanov}. Given a program
and fixed values for some inputs, we can compute the index of a program
with those values built in. Let \(a\) be the number, or
\emph{index}, of a program that decides membership in \(T\).
The quantity \(K(a)\) is the length of a shortest self-delimiting program
that outputs this index. The same tree may have many deciding programs. Any one of their
indices gives a bound. A short description of the index gives a tighter
bound, even on a very long branch.

\begin{lemma}[Selected-bit error bound]\label{lem:forced}
Fix \(0<\tau<1\). For a computable prefix tree \(T\) with deciding
program index \(a\), take any branch \(\omega\) and any prefix length \(L\).
Among the first \(L\) positions, count those where the rule forces the
next bit and \(\PP\) assigns that bit probability at most \(\tau\).
The count is at most \(A_{U,\tau}(K(a)+1)\). With the reference machine,
encodings and program numbering fixed, \(A_{U,\tau}\) depends only on
\(U\) and \(\tau\).
\end{lemma}

\newpage
\pdfbookmark[3]{From squared errors to a count}{forced-count}
\begin{proof}
Write \(I_L\) for the set of forced positions among the first \(L\) bits.
At each \(i\in I_L\), let \(x\) denote the prefix before \(i\), and let
\(c\) be the bit the rule requires there. Define
\[
  e_i=\PP(\bar c\mid x)=1-\PP(c\mid x),\qquad
  D_L=\{i\in I_L:\PP(\omega_i\mid\omega_1\cdots\omega_{i-1})\le\tau\}.
\]
Thus \(e_i\) is the probability assigned to the wrong bit.
We want to bound \(|D_L|\). Each \(i\in D_L\) has \(e_i\ge 1-\tau\).
For example, take \(\tau=0.8\). Which forced positions do we count?
Those where the predictor gives the wrong bit at least a \(20\%\) chance.

\proofstep{Compare the two normalized predictors}
The square-loss theorem of Milovanov~\cite{milovanov} uses a particular
universal semimeasure \(M_*\). Write \(e_i^*\) for the corresponding
probability of the wrong bit, with the same prefix \(x\) and the same
required bit \(c\). The theorem gives a constant \(C_0\ge0\) such that
\[
               \sum_{i\in I_L}(e_i^*)^2\le K(a)+C_0
               \qquad\text{for every } L.
\]
The same \(C_0\) works for every deciding program \(a\), every branch
of the tree it describes and every prefix length \(L\).

Our predictor uses \(M=M_U\). Each of \(M,M_*\) dominates the other up
to a constant factor, since both are universal~\cite[Theorem~8, part~5]{lhg}.
Choose \(A,B>0\) so that for every finite string \(w\),
\[
                M(w)\le A M_*(w),\qquad M_*(w)\le B M(w).
\]
The first inequality bounds the numerator in~\eqref{eq:normalization}.
To bound the denominator from below, apply the second inequality
separately to the two possible next bits and add.
\[
 M(x0)+M(x1)\ \ge\ \frac{M_*(x0)}{B}+\frac{M_*(x1)}{B}
                  =\frac{M_*(x0)+M_*(x1)}{B}.
\]
All these denominators are positive by universality. Substitution gives
\[
 \begin{aligned}
 e_i
  &=\frac{M(x\bar c)}{M(x0)+M(x1)}\\
  &\le\frac{A M_*(x\bar c)}{(M_*(x0)+M_*(x1))/B}\\
  &= AB\,\frac{M_*(x\bar c)}{M_*(x0)+M_*(x1)}
   = AB\,e_i^* .
 \end{aligned}
\]

\proofstep{Turn the sum into a count}
At each \(i\in D_L\) we have \(1-\tau\le e_i\le AB\,e_i^*\).
After dividing by \(AB\) and squaring, we get a fixed positive lower
bound on the contribution of each such position. Summing gives
\[
 |D_L|\left(\frac{1-\tau}{AB}\right)^2
 \le \sum_{i\in D_L}(e_i^*)^2
 \le \sum_{i\in I_L}(e_i^*)^2
 \le K(a)+C_0 .
\]
Dividing by the factor on the left gives
\[
  |D_L|\le\left(\frac{AB}{1-\tau}\right)^2(K(a)+C_0).
\]
The \(+1\) in the lemma lets us include the fixed additive constant, since
\(K(a)+C_0\le (1+C_0)(K(a)+1)\). We may therefore take
\[
              A_{U,\tau}=(1+C_0)\left(\frac{AB}{1-\tau}\right)^2 .
 \qedhere
\]
\end{proof}

\noindent The same bound holds as \(L\) grows. Even on an infinite branch,
only finitely many \emph{forced} positions can fall at or below this fixed
threshold. We count distinct positions along the branch. A free position
never enters the count, however poorly the predictor does there.

\newpage
\subsection{Selecting rounds with a short description}

In Section~\ref{sec:lower} we will examine one position in each of \(R\)
rounds. For some rounds, collected in \(Z\), we cannot guarantee the
value of this bit. For a second set of rounds \(J\), we know both
its value and that its predicted probability fell below the threshold.
There may also be rounds in neither set.

We could ask the tree to check exactly the rounds in \(J\). But then a
program for the tree might have to describe a long list of round numbers.
To use Lemma~\ref{lem:forced}, we want a rule whose description stays
short even when \(J\) is large. We can afford to count just half of \(J\).

\begin{lemma}[Selecting rounds]\label{lem:selector}
Let \([R]=\{1,\ldots,R\}\). Given disjoint sets \(Z,J\subseteq [R]\)
with \(z=|Z|\), there is a set \(S\subseteq [R]\) such that
\[
 S\cap Z=\varnothing,\qquad
 |S\cap J|\ge \tfrac12|J|,\qquad
 K(R,S)=O\bigl(z+\log(R+2)\bigr).
\]
The constant in this bound is independent of \(R,Z,J\).
\end{lemma}

\noindent The fraction \(1/2\) refers to how much of \(J\) we keep.
The set \(S\) may also contain rounds outside \(J\), as long as it
avoids \(Z\). Skipping a round means leaving its bits unchecked.
All rounds stay in the history.

\begin{proof}
First fix a particular pair \(Z,J\). We will estimate how often a
random set meets both requirements on the rounds. We will then use that
estimate to find a short description of a suitable set.

\proofstep{One trial chooses a whole set}
Toss one independent fair coin for each of the \(R\) rounds. Include
round \(r\) in \(S\) exactly when its coin lands heads. To avoid \(Z\),
each of its \(z\) coins must land tails, so
\[
                  \Pr(S\cap Z=\varnothing)=(1/2)^z=2^{-z}.
\]
The coins for \(J\) are separate from the coins for \(Z\).
Conditioning on this event leaves all the coins for \(J\) independent
and fair. Suppose \(k\) coins in \(J\) land heads.
Reversing all the coins in \(J\) gives an equally likely outcome with
\(|J|-k\) heads. Thus getting fewer than half is just as likely as
getting more than half. A tie also counts as a success, so
\[
  \Pr\bigl(|S\cap J|\ge |J|/2\mid S\cap Z=\varnothing\bigr)\ge\tfrac12 .
\]
For example, suppose \(J\) consists of rounds \(1,3,5,7\).
The four coins have \(2^4=16\) equally likely outcomes. Exactly
\(\binom4k\) of them keep \(k\) of these rounds.
\begin{center}
\renewcommand{\arraystretch}{1.13}
\begin{tabular}{@{}lccccc@{}}
\toprule
Number kept from \(J\) & \(0\) & \(1\) & \(2\) & \(3\) & \(4\)\\
\midrule
Number of outcomes & \(1\) & \(4\) & \(6\) & \(4\) & \(1\)\\
At least half kept? & No & No & Yes & Yes & Yes\\
\bottomrule
\end{tabular}
\end{center}
\noindent The conditional probability of keeping at least two is
\((6+4+1)/16=11/16\). When \(J\) is empty, the requirement holds
automatically.

Multiplying the probability of avoiding \(Z\) by the conditional
probability of keeping enough of \(J\), we obtain
\[
 \Pr\bigl(S\cap Z=\varnothing,\ |S\cap J|\ge |J|/2\bigr)
       \ \ge\ 2^{-z}\cdot\tfrac12=2^{-(z+1)}.
\]

\newpage
\pdfbookmark[3]{One list for every pair of sets}{one-list}
\noindent\textbf{One list for every pair.}
For fixed \(R,z\), repeat the entire trial independently
\[
                     N=2^{z+1}(2R+1)
\]
times. Each trial uses \(R\) new coin tosses. The result is a list of
\(N\) subsets of the \emph{same} \(R\) rounds.
We choose \(N\) large enough to make failure unlikely even after
accounting for every possible pair \(Z,J\).

For any fixed pair, each trial fails with probability at most
\(1-2^{-(z+1)}\). The trials are independent, so the probability that
all \(N\) fail is at most
\[
 \begin{aligned}
 (1-2^{-(z+1)})^N
 &\le \exp\bigl(-N\,2^{-(z+1)}\bigr)\\
 &=\exp\bigl(-(2R+1)\bigr),
 \end{aligned}
\]
where we used \(1-x\le\exp(-x)\) and
\(N\,2^{-(z+1)}=2R+1\).

There are \(2^R\) choices for each of two subsets of \([R]\).
The restrictions \(Z\cap J=\varnothing\) and \(|Z|=z\) only reduce the
number of pairs. Thus at most \(2^R\cdot 2^R=4^R\) failure probabilities
enter the union bound. Adding them gives
\[
 \begin{aligned}
 \Pr\bigl(\text{some pair has no suitable entry}\bigr)
 &\le 4^R\exp\bigl(-(2R+1)\bigr)\\
 &=e^{-1}(4/e^2)^R <1,
 \end{aligned}
\]
since \(4<e^2\). Here \(e\) is the base of the natural logarithm.
Consequently there is a list \(S_0,\ldots,S_{N-1}\) such that
\[
 \forall\,\text{admissible }(Z,J)\quad \exists\,s<N\quad
 \bigl[S_s\cap Z=\varnothing\ \text{ and }\ 2|S_s\cap J|\ge |J|\bigr].
\]
The same list serves every pair, although different pairs may need
different entries.

\proofstep{Describe an entry by its number}
Given \(R,z\), a program can enumerate all lists of \(N\) subsets in a
fixed order. For each list, it tests every disjoint pair with \(|Z|=z\)
and checks that at least one entry works for that pair. The search is
finite and the preceding argument guarantees success. Take the first
such list and number its entries from \(0\) to \(N-1\).

For our pair, choose the number \(s\) of a suitable entry. From \(R,z,s\)
alone a program regenerates the list and returns \(R\) and its entry
\(S\) at \(s\). The choice of \(s\) may depend on \(Z,J\).
Once \(s\) is given, the decoder needs neither set. The complexity bounds in Section~\ref{sec:upper} give
\[
 \begin{aligned}
 K(R,S)
 &\le K(R)+K(z)+K(s)+O(1)\\
 &\le 2\log(R+1)+2\log(z+1)+2\log(s+1)+O(1).
 \end{aligned}
\]
Since \(z\le R\), the first two logarithms are at most \(\log(R+1)\)
each. For the third, \(s+1\le N\) gives
\[
 \begin{aligned}
 \log(s+1)&\le\log N=z+1+\log(2R+1)\\
           &\le z+2+\log(R+1),
 \end{aligned}
\]
using \(2R+1\le2(R+1)\) and \(\log 2=1\).
The list can be very long, but we pay only for describing an entry's
index and the two integers needed to recreate the list. Combining the bounds gives
\[
 K(R,S)\le 2z+6\log(R+1)+O(1)=O\bigl(z+\log(R+2)\bigr).
 \qedhere
\]
\end{proof}

\newpage
\section{One history that defeats every short prompt}\label{sec:lower}

Section~\ref{sec:upper} proved that for a computable target, each history
admits a short successful prompt. Here we assume only stationarity.
For the lower bound we need a \emph{single}
history \(h\) for which every prompt below a certain length fails.
The user may read all of \(h\) before choosing the prompt.

Fix \(0<\delta<1/2\), a stationary binary law \(\mu\), and positive
integers \(H,m\). The forecast covers \(H\) bits. The prompts we want to
rule out have length less than \(mH\). We will choose \(m\) in terms of
\(n,H\) only at the end of the proof.

\subsection{A single bit can rule out a prompt}

Let \(X_t\) denote the bit at position \(t\), counting from \(1\).
Since \(\mu(X_1=0)+\mu(X_1=1)=1\), at least one bit has probability
at most \(1/2\). Choose such a bit \(b\) once and keep it fixed. For
example, if \(\mu(X_1=1)=0.7\), take \(b=0\). In a tie either bit works.

Discarding the first \(t-1\) bits of a stationary sequence leaves its
law unchanged. The old \(t\)th bit becomes the first bit of the remaining
sequence. Thus, for the event
\[
                 E_t=\{x\in\B^H:x_t=b\},\qquad 1\le t\le H,
\]
we have
\[
      \mu_H(E_t)=\mu(X_t=b)=\mu(X_1=b)\le\tfrac12.
\]
This is the only property of stationarity that we need. The bits may
be dependent. For instance, toss a fair coin once and repeat the outcome
forever. The resulting sequence is stationary, and all its bits agree.

\proofstep{Choose a probability threshold}
Take the midpoint between \(1/2+\delta\) and \(1\),
\[
 \tau=\frac{(1/2+\delta)+1}{2}=\frac34+\frac{\delta}{2}.
 \qquad
 \tau-\frac12-\delta=\frac{1/2-\delta}{2}>0.
\]
Suppose that after \(hp\) the predictor assigns probability at least
\(\tau\) to \(b\) at some position \(t\) of its \(H\)-bit forecast.
In symbols, \(\PP^H(E_t\mid hp)\ge\tau\). Total variation takes the
largest discrepancy over all events, so
\[
 \begin{aligned}
 \TV\bigl(\PP^H(\cdot\mid hp),\mu_H\bigr)
  &=\max_{E\subseteq\B^H}\big|\PP^H(E\mid hp)-\mu_H(E)\big|\\
  &\ge \big|\PP^H(E_t\mid hp)-\mu_H(E_t)\big|\\
  &\ge \tau-\tfrac12>\delta .
 \end{aligned}
\]
For example, when \(\delta=0.1\) we have \(\tau=0.8\). If the predictor
gives \(b\) probability at least \(0.8\) at the second position, while the
target gives it at most \(0.5\), that one event already gives a gap of at
least \(0.3\). We need no estimate for any other position.

\proofstep{Where to look for that bit}
Mark the offsets \(H,2H,\ldots,mH\) after \(h\). We call these
\emph{checkpoints}. After any prompt shorter than \(mH\), the next
\(H\) bits include a checkpoint. The challenge is to make the probability
of \(b\) high there regardless of what the prompt says or which bits
come between the prompt and that checkpoint.

We build \(h\) by asking when this can go wrong. If some continuation
makes the predictor give \(b\) too little probability at a checkpoint,
we use that continuation to extend the history. Once we prove that
this can happen only a bounded number of times, the history at which
we stop will have the property we need.

\newpage
\subsection{Building the history one round at a time}

Start with \(u_0=1^H0\), a string of \(H\) ones followed by a zero.
This lets a program recover \(H\) later by counting the initial ones.
Let \(u\) be the history built so far, including \(u_0\) and all
completed rounds. A new round would add \(mH\) bits to \(u\).
Its checkpoints are at offsets \(jH\), for \(1\le j\le m\),
\emph{measured from the end of \(u\)}.

\proofquestion{When can we add a round}
Consider a checkpoint \(j\). To ask about the bit at offset \(jH\),
we must first specify the \(jH-1\) bits before it. Call this string \(v\).
We can add a round if some \(j\in\{1,\ldots,m\}\) and some
\(v\in\B^{jH-1}\) satisfy
\begin{equation}\label{eq:continue}
                         \PP(b\mid uv)<\tau .
\end{equation}
Choose any such pair. Write \(v\) and then fill every position from
\(jH\) through \(mH\), including the chosen checkpoint, with \(b\).
The resulting history is
\[
 u'=u\,\underbrace{v}_{jH-1\ \text{bits}}\,
        \underbrace{b^{\,mH-jH+1}}_{mH-jH+1\ \text{bits}} .
\]
The two lengths add to \(mH\). In particular, the bit we write
immediately after \(uv\) is the very bit that received low probability
in~\eqref{eq:continue}. No reply is sampled.

\proofstep{Example}
Take \(H=4\), \(m=3\), \(b=0\) and \(\delta=0.1\), so that
\(\tau=0.8\). The initial history is \texttt{11110}. Each new round
adds \(12\) bits. A dot below stands for one bit of the chosen \(v\).
Spaces separate groups of four bits for readability.
\begin{center}
\renewcommand{\arraystretch}{1.15}
\begin{tabular}{@{}ccrrl@{}}
\toprule
Choice \(j\) & Offset \(jH\) & \(|v|\) & Zeros added after \(v\) & Round written\\
\midrule
1 & 4  & 3  & 9 & \texttt{...0 0000 0000}\\
2 & 8  & 7  & 5 & \texttt{.... ...0 0000}\\
3 & 12 & 11 & 1 & \texttt{.... .... ...0}\\
\bottomrule
\end{tabular}
\end{center}
\noindent If \(b=1\), the fill bits in the table would all be ones.
The initial history would still be \texttt{11110}.

For \(j=2\) there are \(2^7\) candidate strings. We can choose
one only if it satisfies~\eqref{eq:continue}. If none does, another
checkpoint might still allow a round. If no pair works at any checkpoint,
the construction stops.

Consider the candidate \(v=\texttt{1011010}\) in the first round.
It would be a legal choice at \(j=2\) precisely if
\[
                 \PP(0\mid\texttt{11110}\,\texttt{1011010})<0.8 .
\]
We use this string only to illustrate the indexing. The bit on the
left of the conditioning bar would be bit \(8\) of the round, bit
\(13\) of the whole string, and the first bit after \(uv\).

\proofstep{What we mean by a run}
A \emph{run} is any finite sequence of rounds added by this rule,
including the sequence of zero rounds. Different choices can lead to
different histories and hence different options in the next round.
We allow a run to end even when another round is possible.
The proof bounds the length of every run. It requires no algorithm
for finding a pair that satisfies~\eqref{eq:continue}.

Write \(j_r,v_r\) for the pair used in round \(r\). If \(y_r\) is the
string added in that round and \(u_r\) is the history after it, then
\[
 y_r=v_r b^{\,mH-j_rH+1},\qquad u_r=u_{r-1}y_r,\qquad
                   |u_r|=H+1+r\,mH .
\]
Thus every completed round moves the starting point of the next round
forward by exactly \(mH\) bits.

\newpage
\subsection{Bounding the number of rounds}

Each round records one instance of~\eqref{eq:continue}. To count all
of them at once, a rule might need the entire list of choices
\(j_1,\ldots,j_R\). We will instead fix one checkpoint index \(j\)
at a time and count how many rounds chose it. The resulting bounds
can be combined, starting at \(j=m\) and working backwards.

\begin{lemma}[Number of rounds]\label{lem:run}
For fixed \(U\) and \(0<\tau<1\), there exists \(G_{U,\tau}>1\)
such that for all \(m,H\ge1\) and either bit \(b\), every run has
at most \(G_{U,\tau}^{\,m}\) rounds.
\end{lemma}

\begin{proof}
The bound holds for the empty run. Consider any run of \(R\ge1\)
rounds. For each \(j=1,\ldots,m\), define
\[
                    J_j=\{r\in[R]:j_r=j\}.
\]
The elements of \(J_j\) are round numbers. Each round chose exactly
one checkpoint, so the sets \(J_1,\ldots,J_m\) partition \([R]\) and
\[
                        R=\sum_{j=1}^m |J_j| .
\]

\proofquestion{Which rounds put \(b\) at checkpoint \(j\)}
Fix \(j\). In round \(r\), the string \(v_r\) ends at offset
\(j_rH-1\). From offset \(j_rH\) onwards, the round contains only
copies of \(b\). Compare the checkpoint we are examining with the
one that the round chose.
\begin{center}
\renewcommand{\arraystretch}{1.22}
\begin{tabular}{@{}llll@{}}
\toprule
Choice & Position \(jH\) in the round & Bit & Is~\eqref{eq:continue} guaranteed at \(j\)?\\
\midrule
\(j_r<j\) & Among the later copies of \(b\) & \(b\) & No\\
\(j_r=j\) & At the first copy of \(b\) & \(b\) & Yes\\
\(j_r>j\) & Inside \(v_r\) & Either bit & No\\
\bottomrule
\end{tabular}
\end{center}
\noindent In the first row the predictor saw additional bits after
\(v_r\) before it reached offset \(jH\). Indeed, when \(j_r<j\), equation~\eqref{eq:continue}
gives us a bound only on the first probability below.
\[
 \PP(b\mid u_{r-1}v_r)
 \qquad\text{and}\qquad
 \PP\bigl(b\mid u_{r-1}v_r b^{(j-j_r)H}\bigr).
\]
The second is the forecast at checkpoint \(j\). The two prefixes are
different, so the guarantee need not carry over.

\proofquestion{Which rounds must a rule skip}
To require \(b\) at checkpoint \(j\), we can safely use the first two
rows. We skip the third row because \(v_r\) may contain \(1-b\) at
that offset. Write
\[
 Z_j=\{r\in[R]:j_r>j\}
     =\bigcup_{i=j+1}^m J_i,\qquad
 |Z_j|=\sum_{i=j+1}^m |J_i|.
\]
The \(J_i\) are disjoint, so the sum counts each round in \(Z_j\) exactly once.
In particular \(Z_m=\varnothing\).

Since \(J_j\cap Z_j=\varnothing\), Lemma~\ref{lem:selector} gives
a set \(S\) for this \(j\) with
\[
 S\cap Z_j=\varnothing,\quad
 |J_j\cap S|\ge \tfrac12|J_j|,\quad
 K(R,S)=O\bigl(|Z_j|+\log(R+2)\bigr).
\]
Avoiding \(Z_j\) guarantees the bit \(b\) in \emph{every} selected
round. Keeping at least half of \(J_j\) guarantees that at least
\(|J_j|/2\) selected rounds satisfy~\eqref{eq:continue} at checkpoint
\(j\). The two guarantees have different roles in the count.

\newpage
\pdfbookmark[3]{The recorded bits and the tree}{check-tree}
\noindent\textbf{How the recorded bits and the rule fit together.}
The construction has already written all \(R\) rounds. We now give
a rule for checking a string. In each round in \(S\), the rule
requires \(b\) at checkpoint \(j\). It leaves all other bits free.

For an illustration, take \(H=4\), \(m=3\), \(b=0\), and suppose
the six choices were \(2,1,3,2,3,1\). For \(j=2\) we have
\[
 J_1=\{2,6\},\qquad J_2=\{1,4\},\qquad J_3=Z_2=\{3,5\}.
\]
The set \(S=\{1,2,6\}\) illustrates the two selection conditions.
It avoids \(Z_2\) and keeps one of the two rounds in \(J_2\).
The proof uses a set that also has the complexity bound of
Lemma~\ref{lem:selector}.

\begin{center}
\renewcommand{\arraystretch}{1.12}
\begin{tabular}{@{}rcccl@{}}
\toprule
Round \(r\) & \(j_r\) & Bits filled by the construction & \(r\in S\)? & Bits the rule checks\\
\midrule
1 & 2 & \texttt{.... ...0 0000} & Yes & \texttt{**** ***0 ****}\\
2 & 1 & \texttt{...0 0000 0000} & Yes & \texttt{**** ***0 ****}\\
3 & 3 & \texttt{.... .... ...0} & No  & \texttt{**** **** ****}\\
4 & 2 & \texttt{.... ...0 0000} & No  & \texttt{**** **** ****}\\
5 & 3 & \texttt{.... .... ...0} & No  & \texttt{**** **** ****}\\
6 & 1 & \texttt{...0 0000 0000} & Yes & \texttt{**** ***0 ****}\\
\bottomrule
\end{tabular}
\end{center}
\noindent A dot stands for a bit already chosen in \(v_r\). A star means
that the rule accepts either bit. For example, the last four zeros in
round 1 stay in the history even though the rule checks only bit 8.
Only round 1 belongs to \(J_2\cap S\). Here \(|J_2\cap S|/|J_2|=1/2\),
although just one of the three rounds in \(S\) belongs to \(J_2\).

\proofstep{Decide membership in the tree \(T\)}
Use \(m,j,b,R,S\) as fixed program data. On input \(x\), accept if
\(x\) contains no zero or starts with zero. Otherwise let \(k\) be the number of ones
before the first zero. For each \(r\in S\), compute
\[
        i_r=\underbrace{(k+1)}_{\text{initial string}}
             +\underbrace{(r-1)mk}_{\text{earlier rounds}}
             +\underbrace{jk}_{\text{offset in round }r}.
\]
Check \(x_{i_r}=b\) whenever \(i_r\le |x|\). Accept if all checks pass.
Our constructed history begins with \(1^H0\), so on this input \(k=H\).
In the example these positions are \(13,25,73\).
An input of length \(30\) with the same initial string reaches only
the first two. In particular, the following strings reach the
first check, at bit \(5+8=13\).
\[
 \texttt{11110}\,\texttt{1011010}\,\mathbf{0}\ \in T,\qquad
 \texttt{11110}\,\texttt{1011010}\,\mathbf{1}\ \notin T .
\]
The rule permits both choices again at bit \(14\) after the accepted
string. This test uses no probabilities and needs no list of the \(j_r\).

The test halts on every input. Let \(T\) be the set of all strings it
accepts. It is a prefix tree because shortening a string can only
remove checks. In particular,
a prefix ending before the first zero passes automatically.

\proofstep{Place the run on a branch}
The tree contains \(u_R\) because every selected round has \(j_r\le j\).
Append copies of \(b\) forever to obtain the branch
\[
               \omega=\underbrace{1^H0\,y_1\cdots y_R}_{u_R}\,b^\infty.
\]
Each round's fill bits are already in \(u_R\). The infinite tail
extends this string to a branch of \(T\). It adds no rounds and
contributes no positions to our count.

\newpage
\pdfbookmark[3]{Counting distinct positions}{positions}
\noindent\textbf{The cost of describing the rule.}
A fixed compiler takes \(m,j,b,R,S\), inserts them into the program
just described, and returns its index \(a\). Thus
\(a=f(m,j,b,R,S)\) for a fixed computable function \(f\).
The program reads \(H\) from its input. This is why the bound below
has no term \(K(H)\). Nor must the program find \(S\) from the
predictor's probabilities. It receives a description of \(S\) as
part of its data.

By the computable transformation and subadditivity bounds in
Section~\ref{sec:upper},
\[
 \begin{aligned}
 K(a)&\le K(m,j,b,R,S)+O(1)\\
     &\le K(m,j)+K(b)+K(R,S)+O(1).
 \end{aligned}
\]
There are only two possibilities for \(b\), so \(K(b)=O(1)\).
Adding \(1\) to match Lemma~\ref{lem:forced} changes only the constant.
Hence
\[
                 K(a)+1\le K(m,j)+K(R,S)+O(1).
\]
For the first pair, the integer complexity bound and \(j\le m\) give
\[
 \begin{aligned}
 K(m,j)&\le 2\log(m+1)+2\log(j+1)+O(1)\\
       &\le 4\log(m+1)+O(1).
 \end{aligned}
\]
For the second pair, Lemma~\ref{lem:selector} gives
\(K(R,S)=O(|Z_j|+\log(R+2))\).
Combining the bounds, we can choose a constant \(C_1>0\) such that
\[
        K(a)+1\le C_1\bigl(|Z_j|+\log(R+2)+\log(m+2)\bigr).
\]
The same \(C_1\) works for both values of \(b\) and for every choice of
the round and checkpoint parameters.

\proofstep{Apply the count in Lemma~\ref{lem:forced}}
Take \(r\in J_j\cap S\). Membership in \(S\) means the rule forces
\(b\) at \(i_r\). Membership in \(J_j\) means that \(j_r=j\), so the
prefix just before \(i_r\) is exactly \(u_{r-1}v_r\). By~\eqref{eq:continue},
\[
             \PP(b\mid u_{r-1}v_r)<\tau .
\]
Although the offset \(jH\) is the same in every round, the bits we count
occupy different positions in the sequence. For \(r_2>r_1\),
\[
             i_{r_2}-i_{r_1}=(r_2-r_1)mH>0 .
\]
Thus each round in \(J_j\cap S\) contributes a separate position to
the count in Lemma~\ref{lem:forced}. Apply that lemma with \(L=|u_R|\)
and use the fraction retained by Lemma~\ref{lem:selector} to get
\[
          \tfrac12|J_j|\le |J_j\cap S|\le A_{U,\tau}(K(a)+1).
\]
Multiplying by \(2\) and substituting the bound on \(K(a)+1\) yields
\[
 |J_j|\le 2 A_{U,\tau} C_1
       \bigl(|Z_j|+\log(R+2)+\log(m+2)\bigr).
\]
Replacing \(|Z_j|\) by the sum of the counts for later checkpoints gives
\begin{equation}\label{eq:recur}
  |J_j|\le d\left(\sum_{i=j+1}^{m}|J_i|+\log(R+2)+\log(m+2)\right).
\end{equation}
Here we may take \(d=\max\{1,2A_{U,\tau}C_1\}\). Each \(j\) can use
its own set \(S\) and its own tree, but one \(d\) works for all of them.

\newpage
\pdfbookmark[3]{Solving the recurrence}{backwards}
\noindent\textbf{Count backwards from the last checkpoint.}
The sum in~\eqref{eq:recur} is empty when \(j=m\).
Once we bound \(|J_m|\), we can use it to bound \(|J_{m-1}|\),
then use both bounds for \(|J_{m-2}|\), and so on. Put
\[
 F=\log(R+2)+\log(m+2),\qquad
 B_j=\sum_{i=j}^{m}|J_i|,\qquad B_{m+1}=0.
\]
Thus \(B_j\) counts rounds that chose checkpoint \(j\) or a later one.
For instance, in our six-round example each \(J_j\) has two members, so
\[
        B_4=0,\qquad B_3=2,\qquad B_2=4,\qquad B_1=6.
\]
In general \(B_1=R\) and \(B_j=|J_j|+B_{j+1}\).
Equation~\eqref{eq:recur} says \(|J_j|\le d(B_{j+1}+F)\).
Add \(B_{j+1}+F\) to both sides so the same expression appears
at consecutive indices. This gives
\[
 \begin{aligned}
 B_j+F
   &=|J_j|+B_{j+1}+F\\
   &\le d(B_{j+1}+F)+(B_{j+1}+F)\\
   &=(1+d)(B_{j+1}+F).
 \end{aligned}
\]
Starting with \(B_{m+1}=0\), the first two steps (the second for
\(m\ge2\)) are
\[
 \begin{aligned}
 B_m+F     &\le (1+d)(B_{m+1}+F)=(1+d)F,\\
 B_{m-1}+F &\le (1+d)(B_m+F)\le(1+d)^2F.
 \end{aligned}
\]
Each step adds one factor \(1+d\). After \(m\) steps we have
\[
        R=B_1\le B_1+F\le(1+d)^m(B_{m+1}+F)=(1+d)^mF.
\]

\proofstep{Remove \(R\) from the right-hand side}
The quantity \(F\) still contains the unknown round count \(R\).
If \(R<m\), we already have \(R<m\le 2^m\).
If \(R\ge m\), monotonicity of the logarithm gives
\[
 F=\log(R+2)+\log(m+2)\le 2\log(R+2).
\]
It helps to replace the logarithm by a multiple of \(\sqrt R\),
since we can then divide both sides by \(\sqrt R\).
For all \(R\ge1\) we have \(R+2\le (1+\sqrt R)^2\).
Using the elementary bound \(\ln(1+x)\le x\) for \(x\ge0\) gives
\[
 2\log(R+2)\le 4\log(1+\sqrt R)
             =\frac{4\ln(1+\sqrt R)}{\ln 2}
             \le C\sqrt R,\qquad C=\frac{4}{\ln 2}.
\]
Substituting in the bound for \(R\), dividing by \(\sqrt R>0\), and
then squaring gives
\[
 \begin{aligned}
        R &\le C(1+d)^m\sqrt R,\\
   \sqrt R&\le C(1+d)^m,\\
        R &\le C^2(1+d)^{2m}.
 \end{aligned}
\]
Since \(C\ge1\) and \(m\ge1\),
\[
 C^2(1+d)^{2m}\le C^{2m}(1+d)^{2m}
                 =\bigl(C^2(1+d)^2\bigr)^m.
\]
Both cases therefore give \(R\le G_{U,\tau}^{\,m}\) with
\[
                 G_{U,\tau}=\max\{2,C^2(1+d)^2\}.
\]
This bound holds for every \(H\) and every choice of rounds.
If we could keep adding rounds, the first
\(\lfloor G_{U,\tau}^m\rfloor+1\) rounds alone would exceed the bound.
\end{proof}

\newpage
\subsection{What must hold when the construction stops?}

We can now choose the history \(h\). The key is to take a run with
as many rounds as possible. If even one way of reaching a future
checkpoint still gave \(b\) low probability, we could add another
round.

\begin{proposition}[One history for all short prompts]\label{prop:hard}
Fix \(U\) and \(0<\delta<1/2\). There is a constant \(a_{U,\delta}\ge1\)
such that for every stationary binary law \(\mu\) and every \(m,H\ge1\),
there is a history \(h\) with
\[
  |h|\le H\,2^{a_{U,\delta}m}
\]
such that every prompt \(p\) of length less than \(mH\) satisfies
\[
             \TV\bigl(\PP^H(\cdot\mid hp),\mu_H\bigr)>\delta .
\]
\end{proposition}

\begin{proof}
Use the bit \(b\) chosen for \(\mu\) and the threshold
\(\tau=3/4+\delta/2\). Write \(G=G_{U,\tau}\).
Let \(\mathcal R\) be the set of round counts attained by legal runs.
The empty run is legal, and Lemma~\ref{lem:run} applies to every run, so
\[
                 0\in\mathcal R\subseteq\{0,1,\ldots,\lfloor G^m\rfloor\}.
\]
This nonempty finite set has a largest member \(R_{\max}\).
Choose a run that attains it and let
\[
               h=u_{R_{\max}}=1^H0\,y_1\cdots y_{R_{\max}} .
\]
The maximum may be smaller than \(G^m\). If the very first round is
impossible, \(R_{\max}=0\) and \(h=1^H0\).

\proofquestion{How long is this history}
The initial string costs \(H+1\) bits and each completed round adds
\(mH\) bits. Since \(H\ge1\) and \(G^m\ge1\),
\[
 \begin{aligned}
 |h| &= H+1+mH R_{\max}\\
     &\le H+1+mHG^m\\
     &\le H(2+mG^m)\\
     &\le H(m+2)G^m.
 \end{aligned}
\]
For every integer \(m\ge1\), the binomial expansion gives
\(3^m=(1+2)^m\ge1+2m\ge m+2\). To write the bound as a power of
two, take \(a_{U,\delta}=\log(3G)\ge1\). Since \(2^{a_{U,\delta}}=3G\),
\[
        |h|\le H\,3^m G^m=H(3G)^m=H(2^{a_{U,\delta}})^m
             =H\,2^{a_{U,\delta}m}.
\]
The same \(G\) works for both bits, and \(\tau\) depends only on
\(\delta\). Hence \(a_{U,\delta}\) is independent of \(\mu,m,H\).

\proofstep{Why the inequality reverses}
Suppose just one pair \(j,v\) with \(1\le j\le m\) and \(|v|=jH-1\)
satisfied \(\PP(b\mid hv)<\tau\). Appending \(v b^{mH-jH+1}\)
would give a legal run of \(R_{\max}+1\) rounds. This contradicts
the choice of the run. We conclude that
\begin{equation}\label{eq:barrier}
 \PP(b\mid hv)\ge\tau
 \qquad\text{for every }1\le j\le m\text{ and every }v\in\B^{jH-1}.
\end{equation}
A single witness was enough to continue under~\eqref{eq:continue}.
Maximality rules out \emph{every} witness. The strings \(v\) in
\eqref{eq:barrier} are possible continuations after the completed
history \(h\). None of them is included in the length we just bounded.

\newpage
\pdfbookmark[3]{Where the prompt ends}{prompt-end}
\noindent\textbf{Where are the checkpoints now?}
The checkpoints used in constructing \(h\) are already in the past.
Equation~\eqref{eq:barrier} concerns the offsets at which we would
have tested the \emph{next} round. That round was never added.
The offsets \(H,2H,\ldots,mH\) are measured from the end of \(h\).

For example, if a longest run had six rounds with \(H=4\) and \(m=3\),
then \(|h|=5+6\cdot12=77\). Its last completed round occupied positions
\(66\) through \(77\). Its checkpoints were \(69,73,77\).
The next three checkpoints would be at positions \(81,85,89\).

Now suppose a user appends a six-bit prompt \(p\). The history seen
by the predictor becomes \(hp\), of length \(83\). The next four bits
occupy positions \(84\) through \(87\). The checkpoint at \(85\) is
the second of these four bits.
\begin{center}
\small
\setlength{\tabcolsep}{4.4pt}
\renewcommand{\arraystretch}{1.18}
\begin{tabular}{@{}l*{12}{c}@{}}
\toprule
 &\multicolumn{6}{c}{Prompt \(p\)}
 &\multicolumn{4}{c}{Forecast}
 &\multicolumn{2}{c@{}}{Later}\\
\cmidrule(lr){2-7}\cmidrule(lr){8-11}\cmidrule(l){12-13}
After \(h\) & 1&2&3&\textbf{4}&5&6&7&\textbf{8}&9&10&11&\textbf{12}\\
From the start &78&79&80&\textbf{81}&82&83&84&\textbf{85}&86&87&88&\textbf{89}\\
In the forecast &&&&&&&1&\textbf{2}&3&4&&\\
\bottomrule
\end{tabular}
\end{center}
\noindent Bold numbers mark checkpoints. The prompt covers the first one.
The next one is eight bits after \(h\) but only two bits after \(hp\).
Both descriptions refer to the same position.

\proofstep{Locate a checkpoint for any prompt length}
Take any \(p\) and write \(\ell=|p|<mH\). The first bit to predict is at
offset \(\ell+1\) after \(h\). The first multiple of \(H\) at or beyond
that offset is \(jH\), where
\[
                      j=\left\lceil\frac{\ell+1}{H}\right\rceil .
\]
Since \(1\le\ell+1\le mH\), we have \(1\le j\le m\).
The definition of the ceiling gives \((j-1)H<\ell+1\le jH\).
All offsets are integers, so \((j-1)H\le\ell\), and hence
\[
              \ell<jH\le\ell+H,\qquad
              t=jH-\ell\in\{1,\ldots,H\}.
\]
Thus the checkpoint is bit \(t\) of the forecast after \(hp\).
The example with \(H=4\) and \(m=3\) gives all three possibilities
for \(j\).
\begin{center}
\renewcommand{\arraystretch}{1.13}
\begin{tabular}{@{}cccc@{}}
\toprule
Prompt length \(\ell\) & Next \(j\) & Offset after \(h\) & Position after \(hp\)\\
\midrule
\(0\) to \(3\)  & 1 & \(4\)  & \(4-\ell\)\\
\(4\) to \(7\)  & 2 & \(8\)  & \(8-\ell\)\\
\(8\) to \(11\) & 3 & \(12\) & \(12-\ell\)\\
\bottomrule
\end{tabular}
\end{center}
\noindent In general \(\ell=0\) gives \(t=H\), while \(\ell=mH-1\)
gives \(t=1\). At \(\ell=mH\) all \(m\) checkpoints are already in the
prompt, which explains the strict length limit.

\proofstep{Why the same bound still applies after \(p\)}
Let \(w\) be any possible string of the \(t-1\) bits between the prompt
and the checkpoint. Then
\[
              |pw|=\ell+(t-1)=\ell+(jH-\ell)-1=jH-1 .
\]
Consequently \(v=pw\) is among the strings in~\eqref{eq:barrier}.
Although the prompt changes the predictor's input, that inequality
already covers every such change up to the checkpoint. We have
\[
             \PP(b\mid hpw)\ge\tau
             \qquad\text{for every }w\in\B^{t-1}.
\]

\newpage
\pdfbookmark[3]{Averaging over the intervening bits}{average-bits}
\noindent\textbf{Average over the bits before the checkpoint.}
At the time the prompt ends, we know \(h\) and \(p\), but the intervening
bits \(w\) have yet to be generated. We need the probability of \(b\)
at the checkpoint using only the information in \(hp\).

In the six-bit prompt example, the checkpoint is the second bit to be
predicted. The first bit can be \(0\) or \(1\). Since \(p0\) and \(p1\)
both have length \(7\), equation~\eqref{eq:barrier} gives
\[
              \PP(b\mid hp0)\ge\tau,\qquad
              \PP(b\mid hp1)\ge\tau.
\]
Put \(\rho=\PP(0\mid hp)\). The probability of \(b\) at the second position is
\[
 \rho\,\PP(b\mid hp0)+(1-\rho)\,\PP(b\mid hp1)
 \ \ge\ \rho\tau+(1-\rho)\tau=\tau.
\]
For instance, with \(\rho=0.3\) and \(\tau=0.8\), the lower bound is
\(0.3\cdot0.8+0.7\cdot0.8=0.8\). Any other value of \(\rho\) gives the
same lower bound. No draw from the predictor is needed.

\proofstep{The same calculation for any \(t\)}
The event \(E_t=\{x\in\B^H:x_t=b\}\)
specifies only the bit at position \(t\). Writing \(X_t\) for bit \(t\)
of the forecast after \(hp\), we have
\[
       \PP(X_t=b\mid hp)=\PP^H(E_t\mid hp).
\]
Each string in \(E_t\) begins with \(wb\) for exactly one
\(w\in\B^{t-1}\). Distinct choices of \(w\) give disjoint events.
For fixed \(w\) we may sum over every suffix \(z\) after \(b\).
By the chain rule and normalization,
\[
 \begin{aligned}
 \sum_{z\in\B^{H-t}}\PP(wbz\mid hp)
   &=\PP(wb\mid hp)\sum_{z\in\B^{H-t}}\PP(z\mid hpwb)\\
   &=\PP(wb\mid hp).
 \end{aligned}
\]
Now sum over the possible strings \(w\). The chain rule separates
the probability of the first \(t-1\) bits being \(w\) from the
probability of the next bit being \(b\) given \(w\). In the product
below, the left factor weights the case \(w\), and the right factor
is the forecast in that case.
\[
 \begin{aligned}
 \PP^H(E_t\mid hp)
   &= \sum_{w\in\B^{t-1}}\PP(wb\mid hp)\\
   &= \sum_{w\in\B^{t-1}}\PP(w\mid hp)\,\PP(b\mid hpw)\\
   &\ge \sum_{w\in\B^{t-1}}\PP(w\mid hp)\,\tau\\
   &=\tau\sum_{w\in\B^{t-1}}\PP(w\mid hp)=\tau .
 \end{aligned}
\]
The inequality uses~\eqref{eq:barrier} with \(v=pw\) in every summand.
The last equality holds because the normalized predictor assigns total
probability one to all strings of length \(t-1\). For \(t=1\) the only
such string is \(\eps\). The calculation allows arbitrary dependence
among the forecast bits.

\proofstep{Compare the two probabilities}
Stationarity gave \(\mu_H(E_t)\le1/2\). For this particular prompt,
the event \(E_t\) therefore witnesses the failure,
\[
 \TV\bigl(\PP^H(\cdot\mid hp),\mu_H\bigr)
 \ge\PP^H(E_t\mid hp)-\mu_H(E_t)
 \ge\tau-\tfrac12
 =\delta+\tfrac{1/2-\delta}{2}>\delta .
\]
The forecast can change with the content of \(p\). What holds for
every \(p\) of length less than \(mH\) is the strict error bound above.
The position \(t\) can depend on the length of \(p\), but the history
\(h\) was fixed before we chose any prompt.
\end{proof}

\newpage
\subsection{A lower bound on the length of a successful prompt}

\begin{proof}[Proof of the lower bound~\eqref{eq:lower} in Theorem~\ref{thm:main}]
Keep \(\mu\) stationary and \(0<\delta<1/2\). Write
\(a=a_{U,\delta}\) for the constant in Proposition~\ref{prop:hard}.
For each positive integer \(m\), the proposition gives a history \(h\)
satisfying
\[
               |h|\le H2^{am},\qquad \Lcost(h,H)\ge mH .
\]
The first inequality limits the size of the history we construct.
The second bounds the length of its shortest successful prompt from
below. This minimum is finite by Section~\ref{sec:pointwise}, since
\(\delta>0\), even if \(\mu\) is noncomputable.

What happens if we increase \(m\) by one? The lower bound on prompt
length goes up by \(H\) bits, while the upper bound on history length
grows by a factor of \(2^a\).
We must choose \(m\) so the resulting history still fits within \(n\)
bits.

\proofstep{Choose \(m\) before constructing the history}
Let \(1\le H\le n\) and put \(q=n/H\). The length estimate suffices
whenever
\[
        H2^{am}\le n
        \quad\Longleftrightarrow\quad
        2^{am}\le q
        \quad\Longleftrightarrow\quad
        m\le\frac{\log q}{a}.
\]
The number on the right need not be an integer. Take half of it
to leave room for rounding up, and set
\[
                  s=\frac{\log q}{2a},\qquad m=\lceil s\rceil .
\]
We want \(s\ge1\), so that rounding up increases \(s\) by a factor
of at most two. Solving for \(q\) gives the threshold in~\eqref{eq:lower}.
\[
     s\ge1\quad\Longleftrightarrow\quad
     \log q\ge 2a\quad\Longleftrightarrow\quad
     q\ge 2^{2a}.
\]
Take \(T_{U,\delta}=2^{2a}\) and assume \(q\ge T_{U,\delta}\).
The ceiling rounds \(s\) up by less than one. Since \(s\ge1\),
adding one at most doubles it. Hence
\[
                     s\le m < s+1\le 2s .
\]

\proofstep{Use the upper estimate for \(m\) to bound the history}
Apply Proposition~\ref{prop:hard} with this \(m\).
Since \(m\le 2s\) and \(2as=\log q\),
\[
           |h|\le H2^{am}\le H2^{2as}
                 =H2^{\log q}=Hq=n .
\]
Thus \(h\) is one of the histories in the maximum in~\eqref{eq:worst}.

\proofstep{Use the lower estimate for \(m\) to bound the prompt}
Every successful prompt for this history has length at least \(mH\).
Since \(m\ge s\), we obtain
\[
 \begin{aligned}
 \Rcost(n,H)
    &=\max_{u\in\B^*,\,|u|\le n}\Lcost(u,H)\\
    &\ge \Lcost(h,H)\\
    &\ge mH\ge sH
     =\frac{1}{2a}\,H\log(n/H).
 \end{aligned}
\]
This proves~\eqref{eq:lower}. The two constants are
\[
                 c_{U,\delta}=\frac{1}{2a},\qquad
                 T_{U,\delta}=2^{2a}\ge 2 .
\]
They depend only on \(U,\delta\) and work for every stationary
binary law, including laws that are not computable.
\end{proof}

\newpage
\subsection{When the two bounds agree}

\begin{proof}[Proof of the matching bounds~\eqref{eq:match} in Theorem~\ref{thm:main}]
Now assume that \(\mu\) is computable as well as stationary, so that
we can use both parts of the theorem. Keep \(0<\delta<1/2\),
let \(1\le H\le n\) and suppose
\[
                         q=\frac nH\ge\log(H+4).
\]
This condition does two jobs. It makes the lower bound applicable
for all sufficiently large \(n\), uniformly in \(H\). It also controls
the extra \(\log\log(H+4)\) in the upper bound.

\proofstep{One threshold for all allowed \(H\)}
Write \(T_0=T_{U,\delta}\ge2\).
A large \(n\) alone would not force \(n/H\) to be large. For example,
\(H=n\) would give \(q=1\). Here we also have \(\log(H+4)\le q\).
If \(q\le T_0\), it follows that
\[
         \log(H+4)\le T_0,\qquad H+4\le2^{T_0}.
\]
So \(H\le 2^{T_0}\), and multiplying by \(q\le T_0\) gives
\[
                      n=qH\le T_0\,2^{T_0}.
\]
Thus any allowed pair with \(q\le T_0\) has \(n\le T_0\,2^{T_0}\).
Taking the contrapositive gives
\[
       n>T_0\,2^{T_0}\quad\Longrightarrow\quad q>T_0.
\]
The number \(T_0\,2^{T_0}\) is fixed before \(n,H\) are chosen.
Once \(n\) exceeds it, we may use~\eqref{eq:lower} for
\emph{every} allowed \(H\).

\proofstep{Put both estimates on the same scale}
Write \(c=c_{U,\delta}\) and \(C=C_{U,\mu,\delta}\).
Since \(q\ge2\), we have \(2+q\le2q\) and \(\log q\ge1\). Therefore
\[
                  \log(2+q)\le 1+\log q\le2\log q.
\]
The lower bound~\eqref{eq:lower} now implies
\[
            \Rcost(n,H)\ge cH\log q\ge\tfrac c2 H\log(2+q).
\]
For the upper bound, take logarithms of \(\log(H+4)\le q\). Then
\[
              \log\log(H+4)\le\log q\le\log(2+q).
\]
Thus each of the two terms inside the brackets in~\eqref{eq:upper}
is at most \(\log(2+q)\), and
\[
 \begin{aligned}
 \Rcost(n,H)
   &\le CH\bigl[\log(2+q)+\log\log(H+4)\bigr]\\
   &\le CH\bigl[\log(2+q)+\log q\bigr]\\
   &\le 2CH\log(2+q).
 \end{aligned}
\]
Putting the bounds together and substituting \(q=n/H\) yields
\[
  \frac{c}{2}\,H\log(2+n/H)
  \ \le\ \Rcost(n,H)
  \ \le\ 2C\,H\log(2+n/H).
\]
The factors \(c/2\) and \(2C\) are positive and independent of \(n,H\).
By the definition of \(\Theta\), this proves~\eqref{eq:match},
\[
   \Rcost(n,H)=\Theta_{U,\mu,\delta}\!\bigl(H\log(2+n/H)\bigr).
   \qedhere
\]
\end{proof}

\par\endgroup
\clearpage
\filbreak
\section{What an existing history can cost}\label{sec:log}
\begingroup
\setlength{\abovedisplayskip}{7pt plus 2pt minus 2pt}
\setlength{\belowdisplayskip}{7pt plus 2pt minus 2pt}
\setlength{\abovedisplayshortskip}{3pt plus 2pt}
\setlength{\belowdisplayshortskip}{5pt plus 2pt minus 2pt}
\setlength{\jot}{4pt}
\newcommand{\proofstep}[1]{\par\medskip\noindent\textbf{#1.}\enspace\ignorespaces}

How many extra bits might a prompt need because of an existing history?
We first bound the length of the shortest successful prompt in the
worst case. We then compare that length with the one needed from the
empty history, keeping the predictor, target, tolerance and forecast
length fixed.

\subsection{Can we budget separately for the history and the forecast?}

Fix \(U\), a computable stationary binary law \(\mu\) and
\(0<\delta<1/2\). For a given \(n,H\), equation~\eqref{eq:worst} says
\[
  \Rcost(n,H)=\max_{|h|\le n}\Lcost(h,H).
\]
For each history \(h\), take the length of its shortest successful
prompt. The largest of these lengths is the worst-case cost.
As \(h\) varies, \(H\) stays fixed but the prompt may change.

For one bit, equation~\eqref{eq:match} gives
\(\Rcost(n,1)=\Theta(\log(n+2))\) as \(n\) grows.
Could we keep this allowance for the history and add a fixed number
of prompt bits for each bit we want to predict? Such a budget would
give an upper bound of the form
\[
              \Rcost(n,H)\le A\bigl[H+\log(n+2)\bigr]
\]
with one constant \(A>0\) independent of \(n,H\).
To test this proposal, choose \(H\) so the two terms in the sum are
about the same size.

\begin{corollary}\label{cor:log}
Let \(H_n=\lceil\log n\rceil\) for \(n\ge2\). For every fixed computable
stationary binary law \(\mu\) and every \(0<\delta<1/2\),
\[
      \Rcost(n,H_n)=\Theta_{U,\mu,\delta}\bigl((\log n)^2\bigr)
                         \qquad(n\to\infty).
\]
Consequently, no constant \(A>0\) satisfies
\(\Rcost(n,H)\le A[H+\log(n+2)]\) for all integers \(n,H\)
with \(1\le H\le n\).
\end{corollary}

\begin{proof}
For example, when \(n=2^{10}\) we ask for a forecast of \(10\)
bits. More generally, for an integer \(r\ge1\), setting \(n=2^r\)
gives
\[
        H_n=r,\qquad r\le\log(n+2)\le r+1.
\]
The proposed budget grows linearly in \(r\). We will see why the
required length grows quadratically. The argument below works for
every sufficiently large integer \(n\), including values between
consecutive powers of two.

\proofstep{Check when we may use~\eqref{eq:match}}
For \(n\ge2\), we have
\(1\le H_n\le\log n+1\le n\).
The other condition is \(n/H_n\ge\log(H_n+4)\).
For \(n\ge4\), we have \(H_n+4\le n+4\le2n\), so
\[
 \begin{aligned}
 \log(H_n+4)&\le\log(2n)=\log n+1,\\
 H_n\log(H_n+4)&\le(\log n+1)^2.
 \end{aligned}
\]
The square on the right is at most \(n\) for all sufficiently large
\(n\). To see why, set \(s=\log n\). Then
\((\log n+1)^2/n=(s+1)^2/2^s\to0\) because the denominator grows
faster than the quadratic numerator. Hence
\[
 H_n\log(H_n+4)\le n
 \quad\Longrightarrow\quad \frac{n}{H_n}\ge\log(H_n+4).
\]
We may therefore apply~\eqref{eq:match} once \(n\) is sufficiently
large. We will also use \(H_n\le\log n+1\le\sqrt n\), which follows
by taking square roots in \((\log n+1)^2\le n\).

\newpage
\pdfbookmark[3]{Why the two factors give a square}{two-factors}
\noindent\textbf{Bound both factors in~\eqref{eq:match}.}
Write
\[
                     F_n=H_n\log(2+n/H_n).
\]
The first factor satisfies \(\log n\le H_n\le\log n+1\le2\log n\).
For the second factor, replacing \(n/H_n\) by \(n\) gives only an
upper bound. Division inside a logarithm can change its order of
growth. For instance, \(\log(2+n/H)\) equals the constant \(\log 3\)
when \(H=n\), even as \(\log(2+n)\) grows without bound.
This example concerns the logarithm alone. The choice \(H=n\) lies outside~\eqref{eq:match}.

For our choice of \(H_n\), we have proved \(1\le H_n\le\sqrt n\).
It follows that
\[
              \sqrt n=\frac{n}{\sqrt n}\le\frac{n}{H_n}\le n.
\]
Using the lower and upper estimates separately gives
\[
 \begin{aligned}
 \log(2+n/H_n)&\ge\log\sqrt n=\tfrac12\log n,\\
 \log(2+n/H_n)&\le\log(2+n)\le\log(2n)=1+\log n\le2\log n.
 \end{aligned}
\]
Multiplying the lower bounds and then the upper bounds yields
\[
 \underbrace{\log n\cdot\tfrac12\log n}_{(\log n)^2/2}
 \ \le\ H_n\log(2+n/H_n)\ \le\
 \underbrace{2\log n\cdot2\log n}_{4(\log n)^2}.
\]
Thus \(\tfrac12(\log n)^2\le F_n\le4(\log n)^2\). The two bounds
differ by a constant factor, independent of \(n\).

\proofstep{Why this determines the worst case}
Recall how the two sides of~\eqref{eq:match} were proved.
Section~\ref{sec:upper} gives a successful prompt of length at most
\(C_1F_n\) for \emph{every} history of length at most \(n\).
Section~\ref{sec:lower} gives \emph{one} such history \(h_*\) for
which every prompt shorter than \(c_1F_n\) fails. Here \(c_1,C_1>0\)
are constants independent of \(n\). Thus
\[
 c_1F_n
 \le\Lcost(h_*,H_n)
 \le\underbrace{\max_{|h|\le n}\Lcost(h,H_n)}_{\Rcost(n,H_n)}
 \le C_1F_n.
\]
Some other history might cost more than \(h_*\). We can bound
the maximum without knowing which history attains it. Substituting
the estimates for \(F_n\) gives
\[
 c(\log n)^2\le\Rcost(n,H_n)\le C(\log n)^2,
 \qquad c=c_1/2,\quad C=4C_1 .
\]
Why does only \(n\) appear on the right? The horizon still matters.
We have set \(H=H_n=\lceil\log n\rceil\), so \(n\) now determines it.
Since \(\log n\le H_n\le2\log n\), we can express the same result
in either variable,
\[
 \Rcost(n,H_n)=\Theta_{U,\mu,\delta}\bigl((\log n)^2\bigr)
              =\Theta_{U,\mu,\delta}(H_n^2).
\]
The quadratic rate in \(H_n\) applies when the horizon and the
history length limit are linked in this way.

\proofstep{Rule out the additive bound}
Take any fixed \(A>0\). Since \(H_n\) and \(\log(n+2)\) are both
at most \(1+\log n\le 2\log n\), the proposed budget satisfies
\[
 A\bigl[H_n+\log(n+2)\bigr]
 \le A\bigl[2\log n+2\log n\bigr]=4A\log n .
\]
If this budget sufficed, the lower bound we just proved would imply
\[
        c(\log n)^2\le\Rcost(n,H_n)\le4A\log n.
\]
Dividing by \(c\log n>0\) gives \(\log n\le4A/c\).
Choose \(n\) large enough for the preceding estimates and larger than
\(2^{4A/c}\). This contradicts the last inequality. Thus
the proposed bound fails for arbitrarily large \(n\).
\end{proof}

\newpage
\subsection{One prompt for every forecast length}

In Section~\ref{sec:selection} we fixed \(H\) and asked whether one program could
find a prompt for each history. Now fix the empty history and let \(H\)
vary. For the all-zero target, one prompt works at every horizon.

Write \(\mu=\delta_{0^\infty}\) for the law that assigns probability
one to the infinite sequence \(000\ldots\). Here \(\delta_{0^\infty}\)
denotes a point mass, while \(\delta\) alone denotes the error tolerance.
This law is computable.
To find \(\mu(w)\), check whether \(w\) contains a one. If it does,
return \(0\). Otherwise return \(1\). The law is also stationary,
since discarding the first zero leaves the same infinite sequence.
Thus Corollary~\ref{cor:log} applies even to this simple target.

\begin{corollary}\label{cor:zero}
Fix \(0<\delta<1/2\) and let \(\mu=\delta_{0^\infty}\).
From the empty history, a single prompt \(0^k\), with \(k\) depending
only on \(U,\delta\), succeeds for every \(H\ge1\).
For \(H_n=\lceil\log n\rceil\), the extra length needed in the worst
case satisfies
\[
  \Rcost(n,H_n)-\Lcost(\eps,H_n)
  =\Theta_{U,\delta}\bigl((\log n)^2\bigr)
  \qquad(n\to\infty).
\]
\end{corollary}

\begin{proof}
We choose \(k\) before \(H\) is known. To do this, we study the
probabilities the predictor assigns to longer and longer strings of
zeros.

\proofstep{A positive lower bound for every length}
By universal dominance, \(M(w)\ge c_0\,\mu(w)\) for some \(c_0>0\)
and every finite string \(w\). In this case we can see the bound
directly. A fixed program \(d\) makes \(U\) print zeros forever.
Every input starting with \(d\) produces a sequence beginning with
\(0^j\), whatever \(j\) is. Hence we can take \(c_0=2^{-|d|}\), giving
\[
               M(0^j)\ge c_0\,\mu(0^j)=c_0
               \qquad\text{for every }j\ge0.
\]
Let \(f_j=\PP(0^j)\) be the probability that the first \(j\) bits
are all zero under the normalized predictor. Since every output
begins with the empty string, \(M(\eps)=1\).
Using~\eqref{eq:raw} with \(x=\eps\) and \(y=0^j\) gives
\[
 f_j=\PP(0^j\mid\eps)\ge\frac{M(0^j)}{M(\eps)}
                         =M(0^j)\ge c_0 .
\]

\proofstep{Find the greatest lower bound}
A string that starts with \(j+1\) zeros must start with \(j\) zeros.
Indeed, by the chain rule,
\[
 f_{j+1}=\PP(0^j)\,\PP(0\mid0^j)=f_j\,\PP(0\mid0^j)\le f_j .
\]
Thus \(1=f_0\ge f_1\ge f_2\ge\cdots\ge c_0\). The sequence is
nonincreasing and bounded below, so it converges to its infimum,
\[
                 a=\inf_{j\ge0}f_j=\lim_{j\to\infty}f_j\ge c_0>0.
\]
The program gives one lower bound \(c_0\). The infimum \(a\) is
the greatest lower bound and may be larger.

\proofstep{Choose \(k\) once}
After a prompt of \(k\) zeros, we will use the ratio \(f_{k+H}/f_k\).
Its numerator is always at least \(a\), so we want \(a/f_k>1-\delta\).
This is possible because \(f_k\to a>0\) and hence \(a/f_k\to1\).
More explicitly, \(a/(1-\delta)>a\), so some finite \(k\) satisfies
\[
      a\le f_k<\frac{a}{1-\delta}
      \quad\Longrightarrow\quad
      (1-\delta)f_k<a
      \quad\Longrightarrow\quad
      \frac{a}{f_k}>1-\delta .
\]
If no such \(k\) existed, \(a/(1-\delta)\) would be a lower bound
larger than \(a\). This choice uses only \(U\) and \(\delta\).

\newpage
\pdfbookmark[3]{From the probability of all zeros to total variation}{zero-events}
\noindent\textbf{Forecast after the prompt.}
Supply \(0^k\) as the prompt. These \(k\) bits are given to the
predictor. The next \(H\) bits are the ones to be predicted.
For any \(H\ge1\), the chain rule gives
\[
    f_{k+H}=\PP(0^{k+H})
           =\PP(0^k)\,\PP(0^H\mid0^k)
           =f_k\,\PP(0^H\mid0^k).
\]
Divide by \(f_k>0\). Because the same \(a\) bounds \emph{every}
term of the sequence from below, we have
\[
          \PP(0^H\mid0^k)=\frac{f_{k+H}}{f_k}
                 \ge\frac{a}{f_k}>1-\delta .
\]
For example, after five given zeros the probability of three more
is \(f_8/f_5\). For a longer forecast only the numerator changes.
Its lower bound stays the same.

\proofstep{Events under the all-zero law}
Let \(\Omega=\B^H\) and write \(Q(E)=\PP^H(E\mid0^k)\).
An outcome is a string \(w\in\Omega\). An event \(E\) is a set of
such strings. For each \(E\subseteq\Omega\), the target gives
\[
 \mu_H(E)=\sum_{w\in E}\mu_H(w)
      =\begin{cases}
          1,&0^H\in E,\\
          0,&0^H\notin E.
        \end{cases}
\]
Only \(0^H\) can contribute a nonzero term. An event can contain
other strings and still have probability one, as in the first row
below for \(H=3\).
\begin{center}
\renewcommand{\arraystretch}{1.14}
\begin{tabular}{@{}llcc@{}}
\toprule
Event & Strings in \(E\) & \(\texttt{000}\in E\)? & \(\mu_3(E)\)\\
\midrule
First bit is \(0\) & \texttt{000, 001, 010, 011} & Yes & \(1\)\\
First bit is \(1\) & \texttt{100, 101, 110, 111} & No & \(0\)\\
All bits are \(0\) & \texttt{000} & Yes & \(1\)\\
\bottomrule
\end{tabular}
\end{center}
\noindent The target gives the second event probability zero, but the
predictor can assign it positive probability. We must include that
event in the comparison. The maximum in total variation ranges over
\emph{all} subsets of \(\Omega\). Comparing just the two totals would
always give zero discrepancy, since \(Q(\Omega)=\mu_H(\Omega)=1\).

\proofstep{Find the largest discrepancy}
Write \(q=Q(\{0^H\})=\PP(0^H\mid0^k)\).
If \(0^H\in E\), then \(Q(E)\ge q\), so
\[
             |Q(E)-\mu_H(E)|=1-Q(E)\le1-q.
\]
If \(0^H\notin E\), all strings in \(E\) lie outside \(\{0^H\}\), so
\[
             |Q(E)-\mu_H(E)|=Q(E)
                 \le Q(\Omega\setminus\{0^H\})=1-q.
\]
These cases cover every event. The event \(E=\{0^H\}\) attains
the bound, since the target gives it probability \(1\) and the
predictor gives it probability \(q\). Therefore
\[
 \TV(Q,\mu_H)=\max_{E\subseteq\Omega}|Q(E)-\mu_H(E)|
              =1-q<1-(1-\delta)=\delta.
\]
We can check this by taking half the sum of the absolute differences
over all strings. The difference at \(0^H\) is \(1-q\), and the
differences elsewhere total \(1-q\), giving
\[
 \tfrac12\sum_{w\in\Omega}|Q(\{w\})-\mu_H(w)|
   =\tfrac12\bigl[(1-q)+(1-q)\bigr]=1-q.
\]
The prompt \(0^k\) succeeds. Since a shorter prompt might also work,
\(k\) gives an upper bound on the minimum in~\eqref{eq:local},
\[
               0\le\Lcost(\eps,H)\le k
               \qquad\text{for every }H\ge1 .
\]

\newpage
\pdfbookmark[3]{Comparing histories at the same forecast length}{history-gap}
\noindent\textbf{Compare the two histories at the same forecast length.}
Keep \(U,\mu,\delta\) and \(H\) fixed. Subtracting the same
empty-history cost from each term in the maximum gives
\[
 \begin{aligned}
 \Delta(n,H)&=\Rcost(n,H)-\Lcost(\eps,H)\\
   &=\max_{|h|\le n}\bigl[\Lcost(h,H)-\Lcost(\eps,H)\bigr].
 \end{aligned}
\]
Thus \(\Delta(n,H)\) is the largest increase in the required prompt
length when we replace \(\eps\) by a history of at most \(n\) bits.
The increase can itself depend on \(H\).

Now take \(H=H_n\) in both terms. For all sufficiently large \(n\),
Corollary~\ref{cor:log} and the empty-history estimate give
\[
 \begin{aligned}
 c(\log n)^2 &\le \Rcost(n,H_n) \le C(\log n)^2,\\
 0 &\le \Lcost(\eps,H_n) \le k.
 \end{aligned}
\]
To bound the difference from below, subtract \(k\) from the lower
bound on the worst-case cost. For an upper bound, subtract zero
from the upper bound. This gives
\[
           c(\log n)^2-k\le\Delta(n,H_n)\le C(\log n)^2 .
\]
Here \(k\) stays fixed as \(n\) grows. Once
\(\log n\ge\sqrt{2k/c}\), we have \(k\le(c/2)(\log n)^2\). Subtracting
\(k\) therefore leaves at least half the lower bound,
\[
 c(\log n)^2-k
 \ge c(\log n)^2-\tfrac{c}{2}(\log n)^2
  =\tfrac{c}{2}(\log n)^2 .
\]
Combining the two estimates gives
\[
 \tfrac{c}{2}(\log n)^2\le\Delta(n,H_n)\le C(\log n)^2 .
 \qedhere
\]
\end{proof}

\noindent For the same all-zero target, taking \(H=1\) in~\eqref{eq:match}
and subtracting the bounded empty-history cost gives
\(\Delta(n,1)=\Theta(\log n)\). At \(H_n=\lceil\log n\rceil\), the
increase is \(\Theta((\log n)^2)\). Each comparison holds the forecast
length fixed across histories. Changing that length can change how
much the history costs.
\par\endgroup

\section{What changes if the predictor is computable?}\label{sec:computable}
\begingroup
\setlength{\abovedisplayskip}{6pt plus 1pt minus 1pt}
\setlength{\belowdisplayskip}{6pt plus 1pt minus 1pt}
\setlength{\abovedisplayshortskip}{3pt plus 1pt}
\setlength{\belowdisplayshortskip}{4pt plus 1pt}
\newcommand{\steptext}[1]{\par\medskip\noindent\textbf{#1.}\enspace\ignorespaces}

Suppose we can compute the forecast probabilities, the target probabilities
and the tolerance to any desired accuracy. If every history has a successful
prompt, can a single program always find one?

Yes, if every history has a prompt with error \emph{strictly below} the
tolerance. If all we can guarantee is an error of \emph{at most} the
tolerance, such a program need not exist. This can happen even when
the same two prompts cover all histories.

We now consider a binary predictor \(P\) that specifies a forecast after
every finite history, even one that \(P\) itself would generate with
probability zero. The forecast may also give some continuations probability zero.
Fix a horizon \(H\ge1\), a target distribution \(\mu_H\) and a tolerance
\(0<\delta\le1\). As before, the error after appending \(p\) to \(h\) is
\[
 e_P(h,p)=\TV\bigl(P^H(\cdot\mid hp),\mu_H\bigr).
\]
A prompt succeeds if \(e_P(h,p)\le\delta\), as in~\eqref{eq:local}.

We assume that one algorithm, given a history \(w\), a string
\(y\in\B^H\) and a precision \(s\), returns a rational number within
\(2^{-s}\) of \(P^H(y\mid w)\). We also assume that \(\mu_H(y)\) and
\(\delta\) are computable to any requested precision. These assumptions
let us distinguish two different values once our approximations are
accurate enough. If the values are equal, the approximations alone
may never tell us so.

\newpage
\subsection{How to find a prompt with error below the tolerance}
\label{sec:strict}
\begin{proposition}\label{prop:strict}
Under the computability assumptions of Section~\ref{sec:computable}, suppose
that for every finite history \(h\) some finite prompt \(p\) satisfies
\(e_P(h,p)<\delta\). Then there is a total computable function \(A\)
such that \(e_P(h,A(h))<\delta\) for every \(h\).
\end{proposition}

\begin{proof}
\steptext{Approximate the error}
For fixed \(h,p\) the error is a finite sum,
\[
 e_P(h,p)=\frac12\sum_{y\in\B^H}
       \bigl|P^H(y\mid hp)-\mu_H(y)\bigr|.
\]
To see why, take the event consisting of the strings on which the forecast
exceeds the target. It collects all positive differences. Since both distributions sum
to one, the total excess on this event equals the total deficit on its
complement. Each accounts for half the sum of absolute differences.
No event can give a larger discrepancy.

Approximate each probability in the sum to within \(2^{-(s+H)}\).
Each absolute difference changes by at most \(2\cdot2^{-(s+H)}\).
There are \(2^H\) terms and we divide by two, so the resulting rational
number \(a_s(h,p)\) has error at most \(2^{-s}\). Also compute a rational
\(b_s\) with \(|b_s-\delta|\le2^{-s}\).

\steptext{Search over prompts and precisions together}
List all finite prompts in order of length, starting with \(\eps\).
Break ties lexicographically. At stage \(s=1,2,\ldots\), test the first \(s\) prompts at precision \(s\).
Return the first prompt for which
\[
                  a_s(h,p)+2^{-s}<b_s-2^{-s}.
\]
The left side is an upper bound on the error. The right side is a
lower bound on the tolerance. A prompt that passes must therefore satisfy
\(e_P(h,p)<\delta\). If none passes, go to the next stage. In particular,
we never wait for a decision about a prompt whose error equals \(\delta\).

\steptext{Why the search stops}
Fix \(h\) and take a prompt \(p\) with gap \(g=\delta-e_P(h,p)>0\).
Eventually \(p\) is on the list and \(4\cdot 2^{-s}<g\). At that stage,
\[
 \begin{aligned}
 a_s(h,p)+2^{-s}
 &\le e_P(h,p)+2\cdot2^{-s}\\
 &<\delta-2\cdot2^{-s}\le b_s-2^{-s}.
 \end{aligned}
\]
So the search stops by this stage. The program needs no advance
knowledge of \(p\) or \(g\).
\end{proof}

This is the usual search for a witness to a computably enumerable
relation~\cite[Exercise~4.10]{marks}. The gap can depend on the history.
A longer prompt with a larger gap may pass before a shorter one does.

Now suppose every history has a prompt with error at most \(\delta\).
If \(\delta<1\), choose any computable \(\delta'\) with \(\delta<\delta'\le1\).
Those prompts have error strictly below \(\delta'\), so the search works
at the relaxed tolerance. At \(\delta=1\), every prompt already succeeds.

\newpage
\subsection{When the only successful prompts lie on the boundary}
\label{sec:boundary}

\begin{proposition}\label{prop:boundary}
Fix \(H=1\) and \(\delta=1/4\). Let the target assign probability one
to bit \(0\). There is a computable binary predictor \(P\) such that,
after every history, at least one of the two prompts \(\eps\) and \(0\)
succeeds. No computable
function can choose a successful prompt for every history, even if it
may return a prompt of any length. The minimum length is always zero or
one, yet it too is noncomputable as a function of the history.
\end{proposition}

\begin{proof}
We will mark some finite strings \(w\). After a marked string the predictor
will assign bit \(1\) probability slightly above \(1/4\). After any other
string this probability will be exactly \(1/4\).

\steptext{How we mark strings}
Let \(d(w)\) count the initial ones in \(w\), so \(d(1101)=2\),
\(d(111)=3\) and \(d(\eps)=0\). Fix a computable one-to-one coding
\(c\) of strings by natural numbers. Use an effective list of programs on natural
numbers, \(\varphi_0,\varphi_1,\ldots\), including programs that may
never halt. Mark \(w\) precisely when
\[
             \varphi_{d(w)}(d(w))\ \text{halts with output }c(w).
\]
For each \(i\) at most one string with \(d(w)=i\) can be marked.
The computation \(\varphi_i(i)\) has at most one output, and two
different strings cannot share a code. For example, \(1101\) and
\(11010\) both use program \(2\) on input \(2\). If its output is
\(c(1101)\), the first string is marked and the second is unmarked.

\steptext{Define the predictor}
If \(w\) is marked, let \(t\ge0\) be the first simulation stage at which
we see the required output. Put
\[
 P(1\mid w)=
 \begin{cases}
  1/4+2^{-(t+3)} & \text{if \(w\) is marked at stage \(t\)},\\
  1/4 & \text{if \(w\) is unmarked},
 \end{cases}
 \qquad P(0\mid w)=1-P(1\mid w).
\]
Both probabilities are positive. They define a probability law by the
chain rule. To approximate \(P(1\mid w)\), simulate through stage \(s\).
If we see the mark, return the exact value. Otherwise return \(1/4\).
Any later mark has \(t>s\), so the missed increment is less than \(2^{-s}\).
The complementary probability has the same error bound.

\steptext{Why one of two prompts always works}
Since the target always produces \(0\),
\[
 e_P(h,p)=\tfrac12\bigl(|P(0\mid hp)-1|+|P(1\mid hp)-0|\bigr)=P(1\mid hp).
\]
Thus \(p\) succeeds exactly when \(hp\) is unmarked. Appending a zero
leaves the number of initial ones unchanged, even if \(h\) consists
entirely of ones or is empty. Since \(d(h0)=d(h)\) and \(h0\ne h\), at
most one of \(h,h0\) is marked. If \(h\) is unmarked, \(\eps\) works.
If \(h\) is marked, the one-bit prompt \(0\) works.

\steptext{Why every algorithm fails}
Suppose \(A\) is a total computable selection function. Put \(h_i=1^i0\).
On input \(i\), a program can form \(h_i\), compute \(A(h_i)\), append
it to \(h_i\) and return the code of the entire string. Let \(e\) be
an index of this program. With \(w=h_e A(h_e)\) we have
\[
           \varphi_e(e)=c(w) \qquad\text{and}\qquad d(w)=e.
\]
Indeed, the first zero in \(h_e=1^e0\) fixes \(d(w)\) before the prompt
begins. Hence \(w\) is marked. Whatever the length of its output,
\(A\) fails at \(h_e\).

Finally, if we could compute the shortest length, we could return \(\eps\)
when it is zero and \(0\) otherwise. This would give the very algorithm
we just ruled out.
\end{proof}

\newpage
\noindent\textbf{What makes this example work?}
Every probability in Proposition~\ref{prop:boundary} is a fraction with
a power of two in the denominator. But no algorithm can return the
exact fraction for every \(w\). If it could, comparing that fraction
with \(1/4\) would tell us whether to return \(\eps\) or \(0\).
The proof uses the standard diagonal argument~\cite[Section~23.1]{marks}.
For each history \(1^i0\), at most one prompt fails. Brattka et al.~\cite[Theorem~5.2]{bhk}
study the general problem of making a sequence of choices when each
choice has at most one forbidden option.

Proposition~\ref{prop:strict} restores computable selection for every computable
\(\delta'>1/4\). In this example, for any fixed \(\delta'>1/4\) we can
store an integer \(s\) with \(2^{-s}<\delta'-1/4\) in the program.
If \(h\) is marked by stage \(s\), return \(0\). Otherwise return \(\eps\).
Even a later mark gives error below \(1/4+2^{-s}<\delta'\).

Equality alone need not cause a problem. If a predictor always assigns
bit \(1\) probability \(1/4\), the empty prompt always succeeds at
\(\delta=1/4\).

\medskip
\noindent\textbf{How does this compare with Solomonoff prediction?}
Keep the same target, \(H=1\) and \(\delta=1/4\). For the predictor in
Proposition~\ref{prop:boundary}, every successful prompt has error exactly \(1/4\).
For Solomonoff prediction, \emph{every} history has a prompt with error
strictly below \(1/4\) by Section~\ref{sec:pointwise}. Nevertheless,
\(q_*=0\), so Theorem~\ref{thm:selector} rules out a computable choice.
Here it is the forecast that we cannot compute, as Section~\ref{sec:selection}
also shows directly.

\subsection{What does this tell us about large language models?}\label{sec:llm}
In the example from Section~\ref{sec:result}, let \(q\) be the probability
that the next token is \texttt{Yes}. If the target puts all its mass on
that token, the total variation distance is \(1-q\). Thus \(q\ge 75\%\)
is our success condition with \(H=1\) and \(\delta=1/4\).
In Proposition~\ref{prop:boundary}, bit \(0\) plays the role of \texttt{Yes}.
It is always the more likely bit. The question is whether its probability
reaches \(75\%\).

\medskip
\noindent\textbf{What can a search certify?}
Without further assumptions, finitely many independent draws from the same
next-token distribution cannot establish with certainty that \(q\ge 75\%\).
If \(q=76\%\), a sufficiently accurate approximation with a certified
error bound will show that \(q>75\%\). If \(q=75\%\), the prompt still
succeeds, but the strict test will never accept it.

For any finite vocabulary, suppose we can enumerate the allowed prompts
and approximate \(q\) as above. At stage \(s\), simulate the enumerator
from the start for up to \(s\) steps. Apply the test in
Proposition~\ref{prop:strict} at precision \(s\) to all prompts seen,
even if none are new. This finds a prompt with \(q>75\%\) whenever one exists.
If we can decide exactly whether each prompt is allowed and whether it
succeeds, we can test prompts in order of length and find a shortest
one whenever a solution exists.

\medskip
\noindent\textbf{What changes with a fixed context window?}
We built the predictor in Proposition~\ref{prop:boundary} to test whether
computable probabilities alone suffice. It can distinguish arbitrarily
long histories. Suppose a fixed model's forecast
and the allowed prompts depend only on the last \(L\) tokens. With a finite
vocabulary, only finitely many contexts remain. If each admits a successful
prompt, a finite table can store one per context. This gives a computable
choice. The table may be impractically large, and its existence alone gives
no way to build it from probability approximations.

\medskip
\noindent\textbf{How hard is it to find a prompt?}
Wenliang et al.~\cite{wenliang} study how reliably one can identify
optimal prompts from data. Cosma~\cite{cosma} asks for the shortest prompt
that produces a given text under deterministic decoding.
Yu et al.~\cite[Definition~4.1 and Theorem~4.2]{yu} ask whether there exists
a prompt of polynomially bounded length that meets a specified loss threshold.
The transformer is part of the input. Here we fix the predictor and ask
whether one program can find a successful prompt for every history,
with no time limit.
\par\endgroup
\newpage

\section{The Lean proof}\label{sec:lean}

\noindent\textbf{What does a cost of \(k\) bits mean?}
For \(H\ge1\) and \(\delta>0\), \leanid{finite_cost} gives
\(\Rcost(n,H)=k<\infty\) for any target. Each history of length at most \(n\)
admits a successful prompt of at most \(k\) bits, and some history
needs all \(k\). Under the assumptions of~\eqref{eq:lower},
\leanid{paper_theorem_one} bounds every feasible budget from below,
so the bound applies to \(k\).

\medskip
\noindent\textbf{How do the two proofs of~\eqref{eq:upper} differ?}
Both Lean proofs use uniform domination~\eqref{eq:uniform} and count blocks the same way.
Only the first uses Lemma~\ref{lem:block}, with \(v=\eps\).
For the second, \leanid{chs_computable_law} gives the conditional bound
of~\cite[Theorem~1]{chs}. Given \(x\), a fixed program converts \(e\)
into an index for the comparison law, giving
\mbox{\(K(\nu\mid x)\le K(e\mid x)+O_\mu(1)\)}.

\medskip
\noindent\textbf{How does Lean check Section~\ref{sec:computable}?}
For a nonnegative function \(f\), \leanid{DyadicComputable} means that
one program takes an input \(x\) and a precision \(s\) and returns a natural
number \(k\) with \(|k/2^s-f(x)|\le 2^{-s}\). How do we get \(k\)?
Ask for a rational estimate of \(f(x)\) with one extra bit of accuracy.
Multiply it by \(2^s\), round to the nearest integer and replace any
negative result by zero.

For fixed \(H\), \texttt{StrictKernel.lean} uses one algorithm per word.
At stage \(s\), it adds the absolute differences at precision \(s+H\)
and divides by two. Write the error estimate as \(a/(D2^s)\), where
\(D=2^{H+1}\), and the tolerance estimate as \(b/2^s\).
\texttt{StrictSearch.lean} tests the first \(s\) prompts in length order,
breaking ties lexicographically. The test is \(a+2D<Db\).

For Proposition~\ref{prop:boundary}, Lean checks both the general search at a larger
computable tolerance and the explicit choice between \(\eps\) and \(0\).
All names below are in \leanid{PromptLength}.
\begin{center}
\small
\renewcommand{\arraystretch}{1.04}
\begin{tabular}{@{}ll@{}}
\toprule
Claim in Section~\ref{sec:computable} & Lean declaration\\
\midrule
Computing total variation & \leanid{tv_for_kernel}\\
Searching for a strict inequality & \leanid{strict_search}\\
Proposition~\ref{prop:strict}, probability tables & \leanid{strict_selection_at_level}\\
A law after each history & \leanid{strict_selection_for_kernel}\\
Proposition~\ref{prop:boundary}, the predictor & \leanid{ComputableBoundary.counterexample}\\
The two prompts suffice & \leanid{ComputableBoundary.short_prompt}\\
At most one bad prompt at \(1^i0\) & \leanid{ComputableBoundary.at_most_one_bad}\\
No exact dyadic output for all \(w\) & \leanid{ComputableBoundary.no_exact_dyadic}\\
Noncomputable minimum length & \leanid{ComputableBoundary.no_shortest_length}\\
Checking all assumptions & \leanid{ComputableBoundary.boundary_check}\\
Search at larger tolerances & \leanid{ComputableBoundary.larger_tolerance}\\
Choosing \(\eps\) or \(0\) for \(\delta'>1/4\) & \leanid{ComputableBoundary.two_prompt_algorithm}\\
\bottomrule
\end{tabular}
\end{center}
\texttt{FiniteContext.lean} treats the finite vocabulary in Section~\ref{sec:llm}.

\newpage
\pdfbookmark[2]{One history for all short prompts in Lean}{lean-lower}
\noindent\textbf{How can one history rule out every short prompt?}
Fix a checkpoint \(j\). The list in Lemma~\ref{lem:selector} contains
a set \(S\) that avoids \(Z_j\) and keeps at least half of \(J_j\).
The rule checks the bit at \(jH\) only in rounds in \(S\).
Skipped rounds stay in the history.

The proof of \leanid{checkpoint_counts} uses the description of
\((R,S)\) from Lemma~\ref{lem:selector}, together with \(m,j\) and the bit \(b\).
The rule reads \(H\) from the initial \(1^H0\). Each round in \(S\cap J_j\)
gives a distinct absolute position at which the rule forces \(b\) and the
predictor assigned it probability below \(\tau\). Lemma~\ref{lem:forced}
therefore bounds \(|S\cap J_j|\), hence also \(|J_j|\). Working backwards
from \(j=m\) bounds the length of the run.

At the end of a longest run, no further round is possible.
Equation~\eqref{eq:barrier} therefore holds for every \(j=1,\ldots,m\)
and every string of length \(jH-1\). Every prompt shorter than \(mH\) leaves a checkpoint in
the next \(H\) bits. Averaging over the bits before it gives the error
bound for that prompt. The history is fixed before we choose the prompt.

\medskip
\noindent\textbf{Where to find the proofs.}
All names below belong to the \leanid{PromptLength} namespace.
Lean keeps \(\delta\) as a real parameter. Set \(\delta=1/10\) for the
\texttt{0000} example in Section~\ref{sec:upper}.
\begin{center}
\small
\renewcommand{\arraystretch}{1.08}
\begin{tabular}{@{}ll@{}}
\toprule
Claim & Lean declaration\\
\midrule
Universal simulator & \leanid{exists_universal_simulator}\\
Theorem~\ref{thm:main}, all three bounds & \leanid{paper_theorem_one}\\
Finite cost for any target, \(\delta>0\) & \leanid{finite_cost}\\
Total variation over all events & \leanid{totalVariation_is_max}\\
Worst history and shortest prompt & \leanid{cost_is_max}, \leanid{worst_and_shortest}\\
\addlinespace[3pt]
Uniform domination, \eqref{eq:uniform} & \leanid{UniversalMass.uniform_domination}\\
Lemma~\ref{lem:block}, including the final partial block & \leanid{aligned_block_domination_with_tail}\\
Choosing a block, \eqref{eq:deficit} & \leanid{exists_long_deficit}\\
No allowed run reaches \(B\) blocks & \leanid{no_B_chosen}\\
A successful run with fewer than \(B\) blocks & \leanid{stop_before_bound}\\
Conditional bound for computable laws & \leanid{chs_computable_law}\\
Application to the fair prefix & \leanid{chs_fair_prefix}\\
Two proofs of \eqref{eq:upper} & \leanid{upper_rate}, \leanid{upper_rate_chs}\\

\addlinespace[3pt]
Lemma~\ref{lem:forced}, errors at forced bits & \leanid{few_forced_misses}\\
Lemma~\ref{lem:selector}, list and selection property & \leanid{selector_list}, \leanid{selectorBit_spec}\\
Coding \((R,S)\) and bounding \(K(R,S)\) & \leanid{setCode_injective}, \leanid{selector_complexity}\\
Counting rounds at one checkpoint & \leanid{checkpoint_counts}\\
Lemma~\ref{lem:run}, one \(G\) for both bits & \leanid{run_bound_uniform}\\
At the stopping history, \eqref{eq:barrier} & \leanid{Run.stopped_bias}\\
History length at most \(H(3G)^m\) & \leanid{hard_histories_base}\\
Proposition~\ref{prop:hard}, length at most \(H\,2^{Cm}\) & \leanid{hard_histories}\\
Lower bound on the optimum, \eqref{eq:lower} & \leanid{attained_lower_bound}\\
Matching bounds, \eqref{eq:match} & \leanid{simulator_prompt_length}\\
Fair coin at \(H=1\) & \leanid{fair_endpoint}\\
\addlinespace[3pt]
Corollary~\ref{cor:log}, cost at \(H_n=\lceil\log n\rceil\) & \leanid{log_horizon_prompt_length}\\
Failure of the additive bound & \leanid{additive_fails_eventually}\\
Corollary~\ref{cor:zero}, one prompt for every \(H\) & \leanid{empty_zero_prompt}\\
Extra cost at \(H_n=\lceil\log n\rceil\) & \leanid{zero_extra_log_horizon}\\
Extra cost at \(H=1\) & \leanid{zero_extra_one_bit}\\
\bottomrule
\end{tabular}
\end{center}

\newpage
\pdfbookmark[2]{Prompt selection in Lean}{lean-checks}
\noindent\textbf{How does Lean express the error threshold?}
Appending zeros forever extends any \(H\)-bit probability table to a law \(Q\).
For a least likely word \(y\), the supremum error of each computable
selection function is \(1-Q(y)\). Every individual error is smaller.
We do not need an algorithm to find \(y\). We can write the threshold condition as
\[
 \delta\ge 1-q_* \quad\Longleftrightarrow\quad
 1-\delta\le Q(z)\quad\text{for every }z\in\B^H .
\]

\begin{center}
\small
\renewcommand{\arraystretch}{1.04}
\begin{tabular}{@{}ll@{}}
\toprule
Claim in Section~\ref{sec:selection} & Lean declaration\\
\midrule
Extending the finite target & \leanid{finite_extension}\\
Existence of a least likely word & \leanid{rare_word}\\
Minimum mass \(q_*\le 2^{-H}\) & \leanid{least_mass_le_average}\\
Theorem~\ref{thm:selector} for a finite table & \leanid{finite_target_worst_error}\\
Supremum via the path limit & \leanid{supremum_via_path}\\
One program for the entire path & \leanid{continuation_program}\\
Strict bound for every \(h,p\) & \leanid{error_lt_threshold}\\
Uniform margin for a computable function & \leanid{computable_margin}\\
Uniform margin without computability & \leanid{unrestricted_margin}\\
Limit from any starting history & \leanid{computable_error_limit}\\
Prefix mass \(a_n\le a_0(q_*+\delta)^{k_n}\) & \leanid{mass_with_initial_factor}\\
Success count in the first \(n\) steps & \leanid{success_count_bound}\\
Total bound from the prefix counts & \leanid{total_from_prefixes}\\
Exponential contradiction if all steps succeed & \leanid{no_selector_of_rare_word}\\
Both tests for a fixed computable function & \leanid{bothTests}\\
Existence of a computable selection & \leanid{bothSelectors}\\
Rounding to a rational distribution & \leanid{rational_target_approximation}\\
A prompt for any target at fixed \(H\) & \leanid{arbitrary_target_prompt}\\
Number of successful functions & \leanid{mk_successfulRules_arbitrary}\\
Which computable functions succeed & \leanid{successfulRules_inter_computable}\\
All functions succeed at or above the threshold & \leanid{successfulRules_eq_univ}\\
Successful computable functions & \leanid{mk_computable_successful}\\
Successful noncomputable functions & \leanid{mk_noncomputable_successful}\\
No exact selection if \(q_*=0\) & \leanid{zero_mass_empty_family}\\
First shortest prompt, including ties & \leanid{shortestSelection_optimal}\\
Search using the empty-prompt test & \leanid{shortest_of_empty_test}\\
When \(G_\delta\) is computable & \leanid{shortestSelection_iff}\\
Computability of the minimum length & \leanid{shortestLength_iff}\\
Deciding whether the empty prompt works & \leanid{emptySuccess_iff}\\
Empty and complexity-based prompts & \leanid{selection_examples}\\
No uniform computable \(1/4\)-estimate & \leanid{no_quarter_estimator}\\
No computable forecast at fixed \(H\) & \leanid{no_computable_forecast}\\
\bottomrule
\end{tabular}
\end{center}

\noindent\textbf{How does Lean handle a noncomputable target?}
Choose \(L>2\cdot 2^H/\delta\) as in Section~\ref{sec:pointwise}.
Round each probability except the last down to a multiple of \(1/L\).
The word \(1^H\) receives the remaining mass. Its gain equals the
total loss on all other words, which is less than \(\delta/2\).

The finite table of numerators and the common denominator determine
a computable law. The first \(H\) bits have the rounded distribution,
and all later bits are zero. The proof of \leanid{arbitrary_target_prompt}
applies \leanid{upper_rate} to this law with tolerance \(\delta/2\) and
\(n=\max\{|h|,H\}\). The triangle inequality gives error strictly below
\(\delta\) for the original target.

The table may depend on \(H\), the target and \(\delta\).
The proof needs neither a program to construct it from the target
nor a uniform bound on its description length.

\newpage
\pdfbookmark[2]{Checking the proofs}{lean-audit}
\begingroup

\noindent\textbf{How does Lean check the selection results?}
For Theorem~\ref{thm:selector}, one program \(d\) prints the path on every
input tail. The prefix probabilities decrease to a limit of at least
\(2^{-|d|}\). Their successive ratios tend to one, so the error tends to
\(1-q_*\). This gives the supremum and both tests in Section~\ref{sec:tolerances}.

For \(0<\delta<1-q_*\), \texttt{ErrorLimit.lean} counts successes in the
first \(n\) steps. The largest such count is the total number of successes.
If every step succeeded, we would have \(2^{-|d|}\le(q_*+\delta)^n\)
for all \(n\). This is impossible since the right side tends to zero.

At \(\delta=1-q_*\), we have \(e(h,p)<\delta\) for every history \(h\) and prompt \(p\).
Can we keep the error a fixed distance below \(\delta\) for all histories?
Yes, but only with a noncomputable selection function
(\texttt{CheckTolerance.lean}).

\texttt{SuccessfulRules.lean} encodes arbitrary bits in the first bits
of successful prompts. Graphs of functions give the matching upper bound.
\texttt{SelectionCounts.lean} counts the computable and noncomputable members.

For \(\delta>0\), suppose we can decide whether the empty prompt works
after any history. For each prompt \(p\) in the list from
Section~\ref{sec:shortest}, run this test on \(hp\). The first \(p\) that passes
is \(G_\delta(h)\). \texttt{Shortlex.lean} checks the order of the list.
The proof for \(K(h)\) is in
\texttt{SelectionExamples.lean}.

\medskip
\noindent\textbf{How does Lean count the selected rounds?}
In Lemma~\ref{lem:selector}, the code for \(R,|Z|\) and a list index costs at most
\(2|Z|+6\log(R+1)+O(1)\) bits. This bounds \(K(R,S)\).
The tree program uses \((R,S)\) and reads \(H\) from the input.
Lean numbers rounds from zero.

\medskip
\noindent\textbf{Which results do we use?}
We use Lean~4.35.0, Mathlib~\cite{mathlib} and Milovanov's
library~\cite{milovanov} for uniform domination, prefix complexity
and squared error bounds at forced bits.

A run of \(G\) records pairs \((u,y)\) of input and output prefixes.
Each pair means that reading \(u\) suffices to produce \(y\).
Conversely, given a program that enumerates compatible pairs, we
extend the output whenever a pair matching the input gives a longer prefix.
The library
\href{https://github.com/AlexeyMilovanov/kolmogorov-complexity-lean/blob/7fce436c0d93fe3f46b66a28530beb82898848bf/KolmogorovMathlib/MonotoneComplexity/StreamRelationSanitizer.lean#L312}{enumerates programs that list pairs}
and filters out conflicts.
Using the library's
\href{https://github.com/AlexeyMilovanov/kolmogorov-complexity-lean/blob/7fce436c0d93fe3f46b66a28530beb82898848bf/KolmogorovMathlib/MonotoneComplexity/MonotoneOptimality.lean#L77}{encoding of these lists},
\leanid{exists_universal_simulator} in \texttt{Existence.lean}
gives a fixed program \(d\) for each \(G\) such that \(U(d\omega)=G(\omega)\)
for every infinite input \(\omega\). In \texttt{Machine.lean} this gives
\(M_U(y)\ge 2^{-|d|}M_G(y)\), since fair input begins with \(d\)
with probability \(2^{-|d|}\). The bounds hold for every such \(U\).

\medskip\small
\noindent\textbf{How did we check the proofs?}
We rebuilt all 56 project modules and the 207 imported modules of
Milovanov's library. We replayed both sets in Lean's kernel using
\texttt{leanchecker}. See \texttt{verification.txt} for details.

\texttt{CheckUpperCHS.lean} checks the second upper bound without
importing the first proof or either version of Lemma~\ref{lem:block}.
\texttt{CheckSelection.lean} inspects the proof terms for 20 direct
dependencies, including the path limit, the count and the shortest search.

\texttt{Audit.lean} checks 211 declarations, including all 77 names in
the three tables. Across the 56 project modules, Lean found only
propositional extensionality, classical choice and quotient soundness among
732 theorem entries, including generated declarations (730 distinct names).
\par\endgroup

\phantomsection
\pdfbookmark[1]{AI Disclosure Statement}{ai-disclosure}
\section*{AI Disclosure Statement}
The author formulated the research questions addressed in this paper and
developed the main ideas underlying the proofs. Building on these ideas,
the author used ChatGPT to assist in working out the details of the
mathematical proofs and formalizing them in Lean~4. The author carefully
checked and verified the detailed proof steps to ensure that they were
consistent with the author’s own reasoning and intended approach. The
author also used ChatGPT to help search for and review relevant
literature, compare the results with prior work, and draft and revise
the manuscript. The Lean~4 code compiled successfully, and all
formalized proofs were verified by the Lean kernel.

\smallskip
\noindent The author takes full responsibility for the paper and the
accompanying code.
\clearpage

\phantomsection
\pdfbookmark[1]{References}{paper-refs}

\end{document}